\documentclass[runningheads]{llncs}
\usepackage[T1]{fontenc}
\usepackage{graphicx}
\usepackage{amsmath}
\usepackage{mathtools}
\usepackage{amssymb}

\usepackage[colorlinks=true,linkcolor=red,citecolor=blue,urlcolor=blue]{hyperref}

\usepackage{multirow} 
\usepackage{algorithm}
\usepackage{booktabs}
\usepackage{makecell}
\usepackage{pifont}
\usepackage[table]{xcolor}

\usepackage{bm}

\definecolor{GoodGreen}{RGB}{190,235,205}
\definecolor{WarnYellow}{RGB}{255,238,160}

\usepackage[noend]{algpseudocode}

\usepackage{float} 

\let\oldproof\proof
\let\endoldproof\endproof
\renewenvironment{proof}
  {\oldproof}
  {\qed\endoldproof}

\usepackage{tikz}
\usetikzlibrary{arrows.meta,positioning,fit,calc,decorations.pathreplacing}
\usetikzlibrary{arrows.meta,positioning,fit,calc,shapes.multipart}
\makeatletter
\renewcommand\subsubsection{\@startsection{subsubsection}{3}{\z@}%
  {-14\p@ \@plus -4\p@ \@minus -4\p@}%
  {6\p@ \@plus 2\p@}%
  {\normalfont\normalsize\bfseries\boldmath}}
\makeatother
\begin{document}
\title{Full-parameter Extraction of GPT-2}
\author{
  Shi Tang \and
  Sunan Wang\inst{*}
}
\authorrunning{S. Tang and S. Wang}

\institute{
  Shandong University\\
  \email{\{shi.tang,sunan.wang\}@mail.sdu.edu.cn}
}

\maketitle

\begingroup
  \renewcommand{\thefootnote}{\ensuremath{*}}
  \footnotetext{Corresponding author}
\endgroup            

\begin{abstract}
We extract GPT-2 small, with 124 million parameters, twelve blocks, 144 attention heads and \(36{,}864\) GELU neurons, using \(7.5\times10^{8}\) queries and about 15 hours on one NVIDIA A100 GPU.
In each query, the attacker chooses the input vectors after the embedding layer and receives the float64 logits at the last position.
The extraction is functionally equivalent: it recovers all parameters of the model in canonical form, including the readout for all \(50{,}257\) tokens and all \(1{,}024\) position vectors, with every head and neuron in its correct block.
The relative errors of the parameters are at most \(5.5\times10^{-7}\) for the heads and \(8.7\times10^{-5}\) for the neurons.
On \(204{,}800\) positions of real text, the extracted model predicts the same next token as GPT-2 small at every position, and the perplexities of the two models, both \(29.02\), differ by a relative \(2.2\times10^{-7}\).

\end{abstract}
\section{Introduction}
\label{sec:intro}
A model extraction attack recovers the parameters of a neural network from its answers to queries.
Cryptanalytic attacks recover a functionally equivalent model, one that computes the same function as the attacked network.
Carlini et al.~\cite{carlini2020cryptanalytic} and Rolnick and Kording~\cite{rolnick2020reverse} extract ReLU networks in this sense, and Canales-Mart\'{\i}nez et al.~\cite{canales2024polynomial} do so in polynomial time.
Later attacks work from hard labels alone~\cite{chen2024hard,carlini2025polynomial}, reach deeper layers~\cite{foerster2024beyond,liu2026navigating}, and cover convolutional networks~\cite{sun2026cryptanalytic,chen2026algebraic} and recurrent networks~\cite{wei2026cryptanalytic}.
Other attacks handle further activation functions, such as PReLU~\cite{chen2025delving}, LeakyReLU, HardTanh and ELU~\cite{qi2026cryptanalytic}, and GELU and SiLU~\cite{asselineau2026gelu}.
All of these targets are plain deep neural networks, without normalization and without residual connections.

Attacks on Transformers are more recent.
Carlini et al.~\cite{carlini2024stealing} recover the last layer of production language models from their logits, up to a linear transformation.
Bhattamishra et al.~\cite{bhattamishra2026provably} extract an attention layer from queries, but with a single head, and Wang et al.~\cite{wang2026multihead} and Kim and Kim~\cite{kim2026provably} extend the extraction to one layer of multi-head softmax attention, as Chen and Li~\cite{chen2025provably} do for learning from examples.
Shi and Fu~\cite{shi2026glu} extract an isolated GLU feed-forward block.
Each of these targets is a single layer, with no LayerNorm and no residual connection, and Shi and Fu note that ``deriving the required internal block responses from final model outputs remains unsolved''~\cite{shi2026glu}.
This leads to the question that we study in this paper:
\begin{quote}
\emph{Is it possible to extract all parameters of a multi-block Transformer, with LayerNorm and residual connections, from its logits alone?}
\end{quote}
\paragraph{Our Contributions.}
We answer this question in the affirmative: from its logits alone, we extract all parameters of GPT-2 small~\cite{radford2019language}, whose 12 blocks contain 144 attention heads and \(36{,}864\) GELU neurons.
This is the first extraction of all parameters of a trained multi-block Transformer language model.
The attacker controls the input vectors after the embedding layer and observes the logits that the model outputs at the last position of the input sequence, from which the model computes the probabilities of the next token.
Our attack starts from the large-scale limit of LayerNorm, which depends only on the centered input direction.
When the input vectors are scaled up, the outputs of the blocks do not grow with them, so every block receives almost the same input as the first block, and the deep model behaves like a single wide layer.
In this wide layer we extract every attention head and every neuron, and we then find the block that each of them belongs to.
With \(7.5\times10^{8}\) queries we perform a functionally equivalent extraction of GPT-2 small: we recover all of its parameters in canonical form, including the unembedding rows of all \(50{,}257\) tokens and all \(1{,}024\) position vectors, with every head and neuron in its correct block.
The relative errors of the parameters are at most \(5.5\times10^{-7}\) for the heads and \(8.7\times10^{-5}\) for the neurons.
On \(204{,}800\) positions of real text, the extracted model predicts the same next token as GPT-2 small at every position, and the perplexities of the two models, both \(29.02\), differ by a relative \(2.2\times10^{-7}\).

\paragraph{Concurrent Work.}
Zheng et al.~\cite{zheng2026single} extract one Transformer block, with a residual connection, pre-RMSNorm, multi-head attention and a feed-forward network with biased ReLU or SwiGLU, from its output vector at the last position.
Their blocks have random weights and no position encoding, a width of up to 256, 8 heads and \(1{,}024\) neurons, and they are extracted in float64 and also in lower precisions down to bfloat16.
Our attack differs first in depth.
GPT-2 small has 12 blocks, so the attack must separate the contributions of all blocks and find the block of every head and every neuron, a problem that does not arise for a single block.
Second, our attacker observes no block output, only the logits of the whole model, after all 12 blocks, the final LayerNorm and the unembedding.
Third, we extract a trained language model completely, including the unembedding and all position vectors.
Its width is 768, with 144 heads and \(36{,}864\) neurons.

Lin et al.~\cite{lin2026multilayer} extract multi-block Transformers by cryptanalysis.
Their models follow the LLaMA architecture~\cite{touvron2023llama}, with no biases, pre-RMSNorm blocks, rotary position embeddings and SwiGLU feed-forward blocks.
Their attacker observes the residual stream after the last block, with queries computed in 128-bit floating point, and they extract models with random weights of up to six blocks, with width 20, 12 heads and 240 neurons.
Our attack differs in three ways.
In structure, our attacker observes no residual stream, only the logits after the final LayerNorm and the unembedding, and the attacked model has the GPT-2 architecture, with biases in every sublayer.
In precision, our attack works in float64.
In results, we extract a trained model, all parameters of the 12 blocks of GPT-2 small in canonical form, with 144 heads and \(36{,}864\) neurons, the unembedding rows of all \(50{,}257\) tokens and all \(1{,}024\) position vectors.
\section{Preliminaries}
\label{sec:prelim}

\subsection{Notation}
\label{subsec:notation}
Unless otherwise specified, subscript and superscript indices start from \(1\).
\begin{itemize}
\item \([n]\): for a positive integer \(n\), \([n]=\{1,\ldots,n\}\).
\item \(a\): a scalar, written in italics.
\item \(\bm x\): a column vector, written in bold lowercase; its \(i\)-th entry is \(x_i\).
\item \(\bm A\): a matrix, written in bold uppercase; its \(i\)-th row is \(\bm A_{i,:}\),
  its \(j\)-th column is \(\bm A_{:,j}\), and its entry in row \(i\) and column \(j\) is \(A_{i,j}\).
\item \(\cdot^{(\ell)}\): a quantity of the \(\ell\)-th block.
\item \(\cdot_h\), \(\cdot_j\): a quantity of the \(h\)-th attention head, or of the \(j\)-th neuron of the MLP.
\item \(\hat{\cdot}\): a quantity recovered by the attack; for example, \(\hat{\bm\theta}\) is the recovered value of \(\bm\theta\).
\item \(\overline{\,\cdot\,}\): a canonical parameter (Definition~\ref{def:canonical}); for example, \(\overline{\bm W}_{\rm fc}\) is the canonical form of \(\bm W_{\rm fc}\).
\end{itemize}
Table~\ref{tab:notation} lists the symbols of GPT-2 (Section~\ref{subsec:gpt2}) and the canonical parameters that the attack recovers (Section~\ref{subsec:canonical}).

\begin{table}[!htbp]
\centering
\caption{Symbols of GPT-2 and its canonical parameters.}
\label{tab:notation}
\small
\renewcommand{\arraystretch}{1.0}
\begin{tabular}{@{}p{.30\linewidth}@{\hspace{.03\linewidth}}p{.67\linewidth}@{}}
\toprule
Symbol & Meaning \\
\midrule
\(L,\ H\) & Number of blocks and number of heads per block. \\
\(d,\ d_{\rm head},\ d_{\rm ffn}\) & Width of the vectors \(\bm x_t\), head width \(d/H\), and MLP width. \\
\(V,\ N\) & Vocabulary size and length of the input sequence. \\
\midrule
\(\bm X\) & Input sequence in \(\mathbb R^{N\times d}\); its \(t\)-th row \(\bm x_t^\top\) is the input vector at position \(t\). \\
\(\bm P\) & Position matrix in \(\mathbb R^{N\times d}\); its \(t\)-th row \(\bm p_t^\top\) is the learned position vector of position \(t\). \\
\(\bm X^{(\ell)}\) & Output of block \(\ell\), in \(\mathbb R^{N\times d}\); its \(t\)-th row is \(\bm x_t^{(\ell)\top}\), and \(\bm X^{(0)}=\bm X+\bm P\). \\
\(\bm Y^{(\ell)}\) & Output of the attention part of block \(\ell\) (added to \(\bm X^{(\ell-1)}\)), in \(\mathbb R^{N\times d}\); its \(t\)-th row is \(\bm y_t^{(\ell)\top}\). \\
\midrule
\(\mathrm{LN}^{(\ell,1)},\ \mathrm{LN}^{(\ell,2)},\ \mathrm{LN}_f\) & LayerNorms before the attention and before the MLP of block \(\ell\), and the final LayerNorm. \\
\(\bm\gamma^{(\ell,1)},\ \bm\beta^{(\ell,1)}\) & Gain and bias of \(\mathrm{LN}^{(\ell,1)}\), in \(\mathbb R^{d}\); likewise \(\bm\gamma^{(\ell,2)},\bm\beta^{(\ell,2)}\) and \(\bm\gamma_f,\bm\beta_f\). \\
\(\epsilon\) & LayerNorm constant \(10^{-5}\). \\
\midrule
\(\bm Q_h^{(\ell)},\ \bm K_h^{(\ell)},\ \bm V_h^{(\ell)}\) & Query, key, and value matrices of head \(h\) in block \(\ell\), in \(\mathbb R^{d_{\rm head}\times d}\). \\
\(\bm b_{Q,h}^{(\ell)},\ \bm b_{K,h}^{(\ell)},\ \bm b_{V,h}^{(\ell)}\) & Their biases in \(\mathbb R^{d_{\rm head}}\). \\
\(\bm O_h^{(\ell)}\) & Output matrix of head \(h\) in block \(\ell\), in \(\mathbb R^{d\times d_{\rm head}}\). \\
\(\bm b_O^{(\ell)}\) & Output bias of the attention in block \(\ell\), shared by the heads, in \(\mathbb R^{d}\). \\
\midrule
\(\bm W_{\rm fc}^{(\ell)},\ \bm b_{\rm fc}^{(\ell)}\) & Input matrix in \(\mathbb R^{d_{\rm ffn}\times d}\) and bias in \(\mathbb R^{d_{\rm ffn}}\) of the MLP in block \(\ell\). \\
\(\bm W_{\rm pr}^{(\ell)},\ \bm b_{\rm pr}^{(\ell)}\) & Output matrix in \(\mathbb R^{d\times d_{\rm ffn}}\) and bias in \(\mathbb R^{d}\) of the MLP in block \(\ell\). \\
\(\phi\) & GELU activation, applied coordinatewise. \\
\midrule
\(\bm W_U\) & Unembedding (vocabulary) matrix in \(\mathbb R^{V\times d}\), tied to the token embedding matrix in GPT-2. \\
\(F(\bm X)\) & Logit vector in \(\mathbb R^{V}\) at the last position \(N\). \\
\midrule
\(\overline{\bm p}_t\) & \(\bm\Pi\bm p_t\in\mathbb R^{d}\). \\
\(\bm W_h^{(\ell)},\ \bm c_h^{(\ell)}\) & Attention-weight matrix in \(\mathbb R^{d\times d}\) and vector in \(\mathbb R^{d}\) of head \(h\), Eq.~\eqref{eq:can-score}. \\
\(\bm U_h^{(\ell)},\ \overline{\bm b}_O^{(\ell)}\) & Output matrix of head \(h\) in \(\mathbb R^{d\times d}\) and attention bias in \(\mathbb R^{d}\), Eq.~\eqref{eq:can-value}. \\
\(\overline{\bm W}_{\rm fc}^{(\ell)},\ \overline{\bm b}_{\rm fc}^{(\ell)}\) & \(\bm W_{\rm fc}\bm\Gamma\bm\Pi\in\mathbb R^{d_{\rm ffn}\times d}\) and \(\bm W_{\rm fc}\bm\beta+\bm b_{\rm fc}\in\mathbb R^{d_{\rm ffn}}\), Eq.~\eqref{eq:can-neuron}. \\
\(\overline{\bm W}_{\rm pr}^{(\ell)},\ \overline{\bm b}_{\rm pr}^{(\ell)}\) & \(\bm\Pi\bm W_{\rm pr}\in\mathbb R^{d\times d_{\rm ffn}}\) and \(\bm\Pi\bm b_{\rm pr}\in\mathbb R^{d}\), Eq.~\eqref{eq:can-neuron}. \\
\(\overline{\bm W}_U,\ \overline{\bm b}_U\) & \(\bm W_U\bm\Gamma_f\bm\Pi\in\mathbb R^{V\times d}\) and \(\bm W_U\bm\beta_f\in\mathbb R^{V}\), Eq.~\eqref{eq:can-out}. \\
\(\bm\theta\) & All canonical parameters above (Definition~\ref{def:canonical}). \\
\bottomrule
\end{tabular}
\end{table}

\subsection{The GPT-2 Model}
\label{subsec:gpt2}
\begin{figure}[t]
\centering
\includegraphics[width=\linewidth]{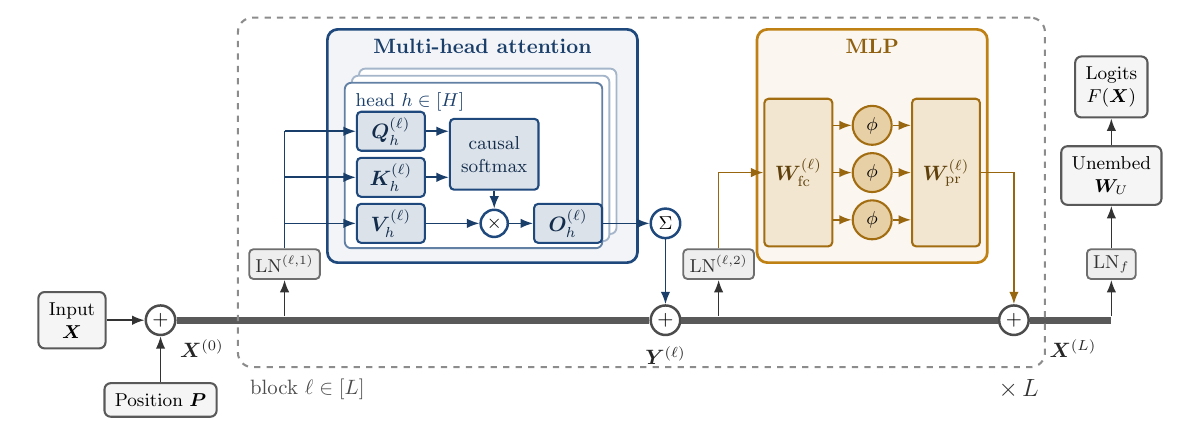}
\caption{GPT-2 (Definition~\ref{def:gpt2}).
Each of the \(L\) blocks applies multi-head attention and an MLP, each after a LayerNorm, and adds their outputs to the residual stream (thick line).
The final LayerNorm and the unembedding \(\bm W_U\) give the logits \(F(\bm X)\) at the last position.}
\label{fig:arch}
\end{figure}

GPT-2~\cite{radford2019language} is a family of Transformer~\cite{vaswani2017attention} language models released by OpenAI.
Given a sequence of tokens, it returns one logit for every token of its vocabulary, and the largest logit gives its prediction of the next token.
We attack GPT-2 small, the smallest model of the family.
It has \(L=12\) blocks with \(H=12\) attention heads each, width \(d=768\), MLP width \(d_{\rm ffn}=3{,}072\), a vocabulary of \(V=50{,}257\) tokens and at most \(1{,}024\) positions, in total \(124\) million parameters.
Figure~\ref{fig:arch} shows its architecture.
The input vectors, plus the position vectors, pass through the \(L\) blocks.
Each block applies multi-head attention and then an MLP, each after a LayerNorm, and adds their outputs to the residual stream.
A final LayerNorm and the unembedding then give the logits.

From the attacker's point of view, GPT-2 is a function \(F\) that maps an input sequence
\[
\bm X=\begin{bmatrix}\bm x_1^\top\\ \vdots\\ \bm x_N^\top\end{bmatrix}\in\mathbb R^{N\times d}
\]
to a logit vector in \(\mathbb R^{V}\), where \(\bm x_t\in\mathbb R^{d}\) is the input vector at position \(t\).
In normal use, \(\bm x_t\) is produced from a token by the embedding layer.
In our setting, the attacker controls \(\bm x_t\) directly, that is, the vector after the embedding layer, and may choose any \(\bm x_t\in\mathbb R^d\).
This subsection defines \(F\): Definitions~\ref{def:ln}--\ref{def:mlp} define LayerNorm, attention, and the MLP, and Definition~\ref{def:gpt2} stacks \(L\) blocks of them.

\begin{definition}[LayerNorm]
\label{def:ln}
A LayerNorm with gain \(\bm\gamma\in\mathbb R^d\) and bias \(\bm\beta\in\mathbb R^d\) maps \(\bm x\in\mathbb R^d\) to
\begin{equation}
\mathrm{LN}(\bm x)=\bm\gamma\odot\frac{\bm\Pi\bm x}{\sqrt{\|\bm\Pi\bm x\|^2/d+\epsilon}}+\bm\beta ,
\label{eq:ln}
\end{equation}
where \(\odot\) is the coordinatewise product, \(\bm 1\in\mathbb R^d\) is the all-ones vector, and \(\bm\Pi=\bm I-\frac1d\bm 1\bm 1^\top\) is the centering matrix,
so that \(\bm\Pi\bm x\) is \(\bm x\) minus its mean and \(\|\bm\Pi\bm x\|^2/d\) is its variance.
We write \(\mathrm{LN}_0\) for the LayerNorm with \(\bm\gamma=\bm 1\) and \(\bm\beta=\bm 0\).
\end{definition}

\begin{definition}[Causal multi-head attention]
\label{def:attn}
Let \(\bm Z\in\mathbb R^{N\times d}\).
At position \(t\in[N]\), head \(h\in[H]\) computes the query, key, and value
\(\bm q_{h,t}=\bm Q_h\bm z_t+\bm b_{Q,h}\), \(\bm k_{h,t}=\bm K_h\bm z_t+\bm b_{K,h}\), and \(\bm v_{h,t}=\bm V_h\bm z_t+\bm b_{V,h}\),
and the attention weights
\begin{equation}
\alpha_{h,t,i}=\frac{\exp\bigl(\bm q_{h,t}^\top\bm k_{h,i}/\sqrt{d_{\rm head}}\bigr)}
{\sum_{i'=1}^{t}\exp\bigl(\bm q_{h,t}^\top\bm k_{h,i'}/\sqrt{d_{\rm head}}\bigr)},\qquad i\in[t].
\label{eq:attn-weight}
\end{equation}
The attention outputs
\(\mathrm{Attn}(\bm Z)_t=\sum_{h=1}^{H}\bm O_h\sum_{i=1}^{t}\alpha_{h,t,i}\,\bm v_{h,i}+\bm b_O\).
\end{definition}

\begin{definition}[MLP]
\label{def:mlp}
For \(\bm z\in\mathbb R^d\), the MLP outputs
\begin{equation}
\mathrm{MLP}(\bm z)=\bm W_{\rm pr}\,\phi\bigl(\bm W_{\rm fc}\bm z+\bm b_{\rm fc}\bigr)+\bm b_{\rm pr},
\label{eq:mlp}
\end{equation}
where \(\phi\) is the GELU activation of GPT-2, applied coordinatewise,
\begin{equation}
\phi(z)=\frac z2\Bigl(1+\tanh\Bigl(\sqrt{2/\pi}\,\bigl(z+0.044715\,z^3\bigr)\Bigr)\Bigr).
\label{eq:gelu}
\end{equation}
\end{definition}

\begin{definition}[GPT-2]
\label{def:gpt2}
Block \(\ell\in[L]\) uses the parameters with superscript \((\ell)\) in Definitions~\ref{def:ln}--\ref{def:mlp}.
For an input \(\bm X\in\mathbb R^{N\times d}\), let \(\bm X^{(0)}=\bm X+\bm P\), where \(\bm P\) is the learned position matrix of Table~\ref{tab:notation}.
For \(\ell=1,\ldots,L\) and \(t\in[N]\),
\begin{align}
\bm y_t^{(\ell)}&=\bm x_t^{(\ell-1)}+\mathrm{Attn}^{(\ell)}\bigl(\mathrm{LN}^{(\ell,1)}(\bm X^{(\ell-1)})\bigr)_t \nonumber\\
&=\bm x_t^{(\ell-1)}+\sum_{h=1}^{H}\bm O_h\sum_{i\le t}\alpha_{h,t,i}\bigl(\bm V_h\,\mathrm{LN}^{(\ell,1)}(\bm x_i^{(\ell-1)})+\bm b_{V,h}\bigr)+\bm b_O,
\label{eq:block-attn}\\
\bm x_t^{(\ell)}&=\bm y_t^{(\ell)}+\mathrm{MLP}^{(\ell)}\bigl(\mathrm{LN}^{(\ell,2)}(\bm y_t^{(\ell)})\bigr) \nonumber\\
&=\bm y_t^{(\ell)}+\bm W_{\rm pr}\,\phi\bigl(\bm W_{\rm fc}\,\mathrm{LN}^{(\ell,2)}(\bm y_t^{(\ell)})+\bm b_{\rm fc}\bigr)+\bm b_{\rm pr}.
\label{eq:block-mlp}
\end{align}
The output is the logit vector at the last position,
\begin{equation}
F(\bm X)=\bm W_U\,\mathrm{LN}_f\bigl(\bm x_N^{(L)}\bigr).
\label{eq:output}
\end{equation}
\end{definition}

\subsection{Canonical Parameters}
\label{subsec:canonical}
Different parameters can define the same \(F\)~\cite{jagielski2020high}, so the parameters of Definition~\ref{def:gpt2} cannot be recovered exactly from \(F\).
For example, let \(\bm A\) be invertible, and replace \(\bm Q_h,\bm b_{Q,h}\) by \(\bm A\bm Q_h,\bm A\bm b_{Q,h}\) and \(\bm K_h,\bm b_{K,h}\) by \(\bm A^{-\top}\bm K_h,\bm A^{-\top}\bm b_{K,h}\).
Then \(\bm q_{h,t}\) becomes \(\bm A\bm q_{h,t}\), \(\bm k_{h,i}\) becomes \(\bm A^{-\top}\bm k_{h,i}\), and \((\bm A\bm q_{h,t})^\top(\bm A^{-\top}\bm k_{h,i})=\bm q_{h,t}^\top\bm k_{h,i}\), so \(F\) is unchanged.
The parameters thus fall into equivalence classes that no query can distinguish,
so we aim instead at functionally equivalent extraction~\cite{jagielski2020high,carlini2020cryptanalytic}, that is, recovering a model that computes \(F\).
We use a canonical parameterization that preserves the function. Parameters that enter \(F\) only through a product are merged into that product, as \cite{bhattamishra2026provably} replace \(\bm K^\top\bm Q\) by \(\bm W\),
and components that \(F\) cannot see are removed.

\subsubsection{LayerNorm.}
By Definition~\ref{def:ln}, \(\mathrm{LN}(\bm x)=\bm\Gamma\,\mathrm{LN}_0(\bm x)+\bm\beta\) with \(\bm\Gamma=\mathrm{diag}(\bm\gamma)\), and
\(\mathrm{LN}_0(\bm x)=\bm\Pi\bm x/\sqrt{\|\bm\Pi\bm x\|^2/d+\epsilon}\).
This gives three properties:
\begin{itemize}
\item[(P1)] \(\bm\Pi\,\mathrm{LN}_0(\bm x)=\mathrm{LN}_0(\bm x)\), since \(\bm\Pi(\bm\Pi\bm x)=\bm\Pi\bm x\);
\item[(P2)] \(\mathrm{LN}_0(\bm x+c\bm 1)=\mathrm{LN}_0(\bm x)\) and hence \(\mathrm{LN}(\bm x+c\bm 1)=\mathrm{LN}(\bm x)\) for every \(c\in\mathbb R\), since \(\bm\Pi\bm 1=\bm 0\);
\item[(P3)] \(\bm\Pi\bm w=\bm 0\) if and only if \(\bm w=c\bm 1\) for some \(c\in\mathbb R\), since \(\bm\Pi\bm w=\bm w-\frac1d(\bm 1^\top\bm w)\bm 1\).
\end{itemize}
As Figure~\ref{fig:arch} shows, the parameters enter \(F\) through two operations:
\begin{itemize}
\item[(O1)] \(\bm A\,\mathrm{LN}(\bm x)+\bm b\): a matrix \(\bm A\) multiplies a LayerNorm output and a bias is added, where \(\bm A\) is one of \(\bm Q_h\), \(\bm K_h\), \(\bm V_h\), \(\bm W_{\rm fc}\), \(\bm W_U\);
\item[(O2)] a matrix multiplies a vector, a bias is added, and the result is added to a vector: \(\bm O_h\) and \(\bm b_O\) in~\eqref{eq:block-attn}, whose result is added to \(\bm x_t^{(\ell-1)}\), and \(\bm W_{\rm pr}\) and \(\bm b_{\rm pr}\) in~\eqref{eq:block-mlp}, whose result is added to \(\bm y_t^{(\ell)}\).
\end{itemize}

\noindent For (O1), substituting \(\mathrm{LN}(\bm x)=\bm\Gamma\,\mathrm{LN}_0(\bm x)+\bm\beta\) and then (P1) gives
\begin{equation}
\bm A\,\mathrm{LN}(\bm x)+\bm b=\bm A\bm\Gamma\,\mathrm{LN}_0(\bm x)+(\bm A\bm\beta+\bm b)=(\bm A\bm\Gamma\bm\Pi)\,\mathrm{LN}_0(\bm x)+(\bm A\bm\beta+\bm b).
\label{eq:reader}
\end{equation}
We therefore take the matrix \(\bm A\bm\Gamma\bm\Pi\) and the vector \(\bm A\bm\beta+\bm b\) as parameters, in place of \(\bm A\), \(\bm\gamma\), \(\bm\beta\), and \(\bm b\).

\noindent For (O2), we start with \(\bm O_h\) in block \(\ell\).
Replace \(\bm O_h\) by \(\bm O_h+\bm 1\bm v^\top\) for any \(\bm v\in\mathbb R^{d_{\rm head}}\) and keep all other parameters.
\begin{enumerate}
\item Substituting \(\bm O_h+\bm 1\bm v^\top\) into~\eqref{eq:block-attn}, and using \(\bm 1\bm v^\top\bm w=(\bm v^\top\bm w)\bm 1\) for any \(\bm w\in\mathbb R^{d_{\rm head}}\), shows that \(\bm y_t^{(\ell)}\) becomes \(\bm y_t^{(\ell)}+c_t\bm 1\).
Here \(c_t\) is the number
\[
c_t=\bm v^\top\sum_{i\le t}\alpha_{h,t,i}\bigl(\bm V_h\,\mathrm{LN}^{(\ell,1)}(\bm x_i^{(\ell-1)})+\bm b_{V,h}\bigr).
\]
\item By (P2), \(\mathrm{LN}^{(\ell,2)}(\bm y_t^{(\ell)}+c_t\bm 1)=\mathrm{LN}^{(\ell,2)}(\bm y_t^{(\ell)})\).
Substituting into~\eqref{eq:block-mlp} shows that \(\bm x_t^{(\ell)}\) becomes \(\bm y_t^{(\ell)}+c_t\bm 1+\mathrm{MLP}^{(\ell)}\bigl(\mathrm{LN}^{(\ell,2)}(\bm y_t^{(\ell)})\bigr)=\bm x_t^{(\ell)}+c_t\bm 1\).
\item By (P2), \(\mathrm{LN}^{(\ell+1,1)}(\bm x_t^{(\ell)}+c_t\bm 1)=\mathrm{LN}^{(\ell+1,1)}(\bm x_t^{(\ell)})\) for every \(t\), so~\eqref{eq:block-attn} and~\eqref{eq:block-mlp} for block \(\ell+1\) show that \(\bm x_t^{(\ell+1)}\) becomes \(\bm x_t^{(\ell+1)}+c_t\bm 1\).
Repeating this for blocks \(\ell+2,\ldots,L\) shows that \(\bm x_t^{(L)}\) becomes \(\bm x_t^{(L)}+c_t\bm 1\).
\item By~\eqref{eq:output} and (P2), \(F(\bm X)\) becomes \(\bm W_U\,\mathrm{LN}_f(\bm x_N^{(L)}+c_N\bm 1)=F(\bm X)\), so it is unchanged.
\end{enumerate}
So adding \(\bm 1\bm v^\top\) to \(\bm O_h\) does not change \(F\), for every \(\bm v\).
Multiplying by \(\bm\Pi\) on the left removes exactly this term:
\begin{itemize}
\item \(\bm\Pi(\bm O_h+\bm 1\bm v^\top)=\bm\Pi\bm O_h+(\bm\Pi\bm 1)\bm v^\top=\bm\Pi\bm O_h\), since \(\bm\Pi\bm 1=\bm 0\);
\item conversely, if a matrix \(\bm O_h'\) has \(\bm\Pi\bm O_h'=\bm\Pi\bm O_h\), then every column \(\bm w\) of \(\bm O_h'-\bm O_h\) has \(\bm\Pi\bm w=\bm 0\), so by (P3) \(\bm w\) is a multiple of \(\bm 1\); that is, \(\bm O_h'=\bm O_h+\bm 1\bm v^\top\) for some \(\bm v\), and by Steps 1--4 \(\bm O_h'\) gives the same \(F\) as \(\bm O_h\).
\end{itemize}
So all matrices with the same \(\bm\Pi\bm O_h\) give the same \(F\), and we take \(\bm\Pi\bm O_h\) as the parameter.
The same argument applies to \(\bm W_{\rm pr}\), \(\bm b_O\), and \(\bm b_{\rm pr}\), which we replace by \(\bm\Pi\bm W_{\rm pr}\), \(\bm\Pi\bm b_O\), and \(\bm\Pi\bm b_{\rm pr}\).

The position vectors are added to the residual stream in the same way, so the argument also applies to them.
By Definition~\ref{def:gpt2}, \(\bm x_t^{(0)}=\bm x_t+\bm p_t\).
Replacing \(\bm p_t\) by \(\bm p_t+c\bm 1\) for any \(c\in\mathbb R\) changes \(\bm x_t^{(0)}\) to \(\bm x_t^{(0)}+c\bm 1\), and Steps 3--4 with \(\ell=0\) show that \(F\) is unchanged.
By (P3), as for \(\bm O_h\), we take \(\overline{\bm p}_t=\bm\Pi\bm p_t\) as the parameter.

\subsubsection{Attention.}
\paragraph{Attention weights.}
Let \(\bm\Gamma,\bm\beta\) be the gain and bias of \(\mathrm{LN}^{(\ell,1)}\).
By Definition~\ref{def:attn} and~\eqref{eq:reader},
\begin{align}
\bm q_{h,t}&=\bm Q_h\,\mathrm{LN}^{(\ell,1)}(\bm x_t^{(\ell-1)})+\bm b_{Q,h}=\bm Q_h\bm\Gamma\bm\Pi\,\mathrm{LN}_0(\bm x_t^{(\ell-1)})+(\bm Q_h\bm\beta+\bm b_{Q,h}),\label{eq:can-q}\\
\bm k_{h,i}&=\bm K_h\,\mathrm{LN}^{(\ell,1)}(\bm x_i^{(\ell-1)})+\bm b_{K,h}=\bm K_h\bm\Gamma\bm\Pi\,\mathrm{LN}_0(\bm x_i^{(\ell-1)})+(\bm K_h\bm\beta+\bm b_{K,h}).\label{eq:can-k}
\end{align}
Define
\begin{equation}
\bm W_h=\frac{(\bm Q_h\bm\Gamma\bm\Pi)^\top(\bm K_h\bm\Gamma\bm\Pi)}{\sqrt{d_{\rm head}}},\qquad
\bm c_h=\frac{(\bm K_h\bm\Gamma\bm\Pi)^\top(\bm Q_h\bm\beta+\bm b_{Q,h})}{\sqrt{d_{\rm head}}}.
\label{eq:can-score}
\end{equation}
We compute \(\bm q_{h,t}^\top\bm k_{h,i}/\sqrt{d_{\rm head}}\) in three steps.
\begin{enumerate}
\item Substituting~\eqref{eq:can-k} gives \(\bm q_{h,t}^\top\bm k_{h,i}=\bm q_{h,t}^\top\bm K_h\bm\Gamma\bm\Pi\,\mathrm{LN}_0(\bm x_i^{(\ell-1)})+\bm q_{h,t}^\top(\bm K_h\bm\beta+\bm b_{K,h})\).
\item Substituting~\eqref{eq:can-q} into the first term gives
\begin{align*}
\bm q_{h,t}^\top\bm K_h\bm\Gamma\bm\Pi\,\mathrm{LN}_0(\bm x_i^{(\ell-1)})
&=\mathrm{LN}_0(\bm x_t^{(\ell-1)})^\top(\bm Q_h\bm\Gamma\bm\Pi)^\top(\bm K_h\bm\Gamma\bm\Pi)\,\mathrm{LN}_0(\bm x_i^{(\ell-1)})\\
&\quad+(\bm Q_h\bm\beta+\bm b_{Q,h})^\top(\bm K_h\bm\Gamma\bm\Pi)\,\mathrm{LN}_0(\bm x_i^{(\ell-1)}).
\end{align*}
\item Dividing by \(\sqrt{d_{\rm head}}\) and using~\eqref{eq:can-score}, we obtain
\end{enumerate}
\begin{equation}
\frac{\bm q_{h,t}^\top\bm k_{h,i}}{\sqrt{d_{\rm head}}}
=\mathrm{LN}_0(\bm x_t^{(\ell-1)})^\top\bm W_h\,\mathrm{LN}_0(\bm x_i^{(\ell-1)})+\bm c_h^\top\mathrm{LN}_0(\bm x_i^{(\ell-1)})+\frac{\bm q_{h,t}^\top(\bm K_h\bm\beta+\bm b_{K,h})}{\sqrt{d_{\rm head}}}.
\label{eq:can-qk}
\end{equation}
The last term of~\eqref{eq:can-qk} does not depend on \(i\), so in the softmax of~\eqref{eq:attn-weight} its exponential is a common factor of the numerator and the denominator and cancels:
\begin{equation}
\alpha_{h,t,i}=\mathrm{softmax}_{i\le t}\bigl(\mathrm{LN}_0(\bm x_t^{(\ell-1)})^\top\bm W_h\,\mathrm{LN}_0(\bm x_i^{(\ell-1)})+\bm c_h^\top\mathrm{LN}_0(\bm x_i^{(\ell-1)})\bigr).
\label{eq:can-alpha}
\end{equation}
Equation~\eqref{eq:can-alpha} depends on the query and key parameters through the pair \((\bm W_h,\bm c_h)\). The key bias \(\bm b_{K,h}\) cancels in the softmax.

\paragraph{Attention output.}
We rewrite~\eqref{eq:block-attn} in three steps.
{\setlength{\leftmargini}{1.3em}
\begin{enumerate}
\item By Definition~\ref{def:attn}, \eqref{eq:reader}, and \(\sum_{i\le t}\alpha_{h,t,i}=1\),
\begin{equation}
\sum_{i\le t}\alpha_{h,t,i}\bm v_{h,i}=\bm V_h\bm\Gamma\bm\Pi\sum_{i\le t}\alpha_{h,t,i}\,\mathrm{LN}_0(\bm x_i^{(\ell-1)})+(\bm V_h\bm\beta+\bm b_{V,h}).
\label{eq:can-v}
\end{equation}
\item Substituting~\eqref{eq:can-v} into~\eqref{eq:block-attn} gives
\begin{equation}
\bm y_t^{(\ell)}=\bm x_t^{(\ell-1)}+\sum_{h=1}^{H}\bm O_h\bm V_h\bm\Gamma\bm\Pi\sum_{i\le t}\alpha_{h,t,i}\mathrm{LN}_0(\bm x_i^{(\ell-1)})+\bm b_O+\sum_{h=1}^{H}\bm O_h(\bm V_h\bm\beta+\bm b_{V,h}).
\label{eq:can-y0}
\end{equation}
\item Replacing every \(\bm O_h\) by \(\bm\Pi\bm O_h\) and \(\bm b_O\) by \(\bm\Pi\bm b_O\) in~\eqref{eq:can-y0} gives
\begin{equation}
\bm y_t^{(\ell)}=\bm x_t^{(\ell-1)}+\sum_{h=1}^{H}\bm U_h\sum_{i\le t}\alpha_{h,t,i}\,\mathrm{LN}_0(\bm x_i^{(\ell-1)})+\overline{\bm b}_O,
\label{eq:can-y}
\end{equation}
where
\begin{equation}
\bm U_h=\bm\Pi\bm O_h\bm V_h\bm\Gamma\bm\Pi,\qquad
\overline{\bm b}_O=\bm\Pi\Bigl(\bm b_O+\sum_{h=1}^{H}\bm O_h(\bm V_h\bm\beta+\bm b_{V,h})\Bigr).
\label{eq:can-value}
\end{equation}
\end{enumerate}}
\noindent Equation~\eqref{eq:can-y} depends on the value and output parameters through the head maps \(\bm U_h\) and the shared effective bias \(\overline{\bm b}_O\).

\subsubsection{MLP and output layer.}
Let \(\bm\Gamma,\bm\beta\) be the gain and bias of \(\mathrm{LN}^{(\ell,2)}\).
We rewrite~\eqref{eq:block-mlp} in three steps.
{\setlength{\leftmargini}{1.3em}
\begin{enumerate}
\item By~\eqref{eq:reader}, the input of \(\phi\) is
\begin{equation}
\bm W_{\rm fc}\,\mathrm{LN}^{(\ell,2)}(\bm y_t^{(\ell)})+\bm b_{\rm fc}=\bm W_{\rm fc}\bm\Gamma\bm\Pi\,\mathrm{LN}_0(\bm y_t^{(\ell)})+(\bm W_{\rm fc}\bm\beta+\bm b_{\rm fc}).
\label{eq:can-fc}
\end{equation}
\item Substituting~\eqref{eq:can-fc} into~\eqref{eq:block-mlp} gives
\begin{equation}
\bm x_t^{(\ell)}=\bm y_t^{(\ell)}+\bm W_{\rm pr}\,\phi\bigl(\bm W_{\rm fc}\bm\Gamma\bm\Pi\,\mathrm{LN}_0(\bm y_t^{(\ell)})+(\bm W_{\rm fc}\bm\beta+\bm b_{\rm fc})\bigr)+\bm b_{\rm pr}.
\label{eq:can-x0}
\end{equation}
\item Replacing \(\bm W_{\rm pr}\) by \(\bm\Pi\bm W_{\rm pr}\) and \(\bm b_{\rm pr}\) by \(\bm\Pi\bm b_{\rm pr}\) in~\eqref{eq:can-x0} gives
\begin{equation}
\bm x_t^{(\ell)}=\bm y_t^{(\ell)}+\overline{\bm W}_{\rm pr}\,\phi\bigl(\overline{\bm W}_{\rm fc}\,\mathrm{LN}_0(\bm y_t^{(\ell)})+\overline{\bm b}_{\rm fc}\bigr)+\overline{\bm b}_{\rm pr},
\label{eq:can-x}
\end{equation}
where
\begin{equation}
\begin{aligned}
\overline{\bm W}_{\rm fc}&=\bm W_{\rm fc}\bm\Gamma\bm\Pi,&\qquad \overline{\bm b}_{\rm fc}&=\bm W_{\rm fc}\bm\beta+\bm b_{\rm fc},\\
\overline{\bm W}_{\rm pr}&=\bm\Pi\bm W_{\rm pr},&\qquad \overline{\bm b}_{\rm pr}&=\bm\Pi\bm b_{\rm pr}.
\end{aligned}
\label{eq:can-neuron}
\end{equation}
\end{enumerate}}
\noindent In~\eqref{eq:can-x}, \(\bm W_{\rm fc}\), \(\bm b_{\rm fc}\), \(\bm W_{\rm pr}\), and \(\bm b_{\rm pr}\) appear only through \(\overline{\bm W}_{\rm fc}\), \(\overline{\bm b}_{\rm fc}\), \(\overline{\bm W}_{\rm pr}\), and \(\overline{\bm b}_{\rm pr}\), so we take these as parameters.
Neuron \(j\) has the parameters row \(j\) of \(\overline{\bm W}_{\rm fc}\), entry \(j\) of \(\overline{\bm b}_{\rm fc}\), and column \(j\) of \(\overline{\bm W}_{\rm pr}\).

The output layer also multiplies a LayerNorm output, as \(\bm W_{\rm fc}\) does, so the same rewriting applies to it.
Applying~\eqref{eq:reader} to \(\bm W_U\) in~\eqref{eq:output}, with the gain \(\bm\Gamma_f=\mathrm{diag}(\bm\gamma_f)\) and the bias \(\bm\beta_f\) of \(\mathrm{LN}_f\),
\begin{equation}
F(\bm X)=\overline{\bm W}_U\,\mathrm{LN}_0\bigl(\bm x_N^{(L)}\bigr)+\overline{\bm b}_U,\qquad
\overline{\bm W}_U=\bm W_U\bm\Gamma_f\bm\Pi,\qquad
\overline{\bm b}_U=\bm W_U\bm\beta_f .
\label{eq:can-out}
\end{equation}

\begin{definition}[Canonical parameters]
\label{def:canonical}
The canonical parameters \(\bm\theta\) of GPT-2 are
\begin{itemize}
\item the position vectors \(\overline{\bm p}_t\) for \(t\in[N]\);
\item for every block \(\ell\in[L]\): \(\bm W_h^{(\ell)}\), \(\bm c_h^{(\ell)}\), \(\bm U_h^{(\ell)}\) for \(h\in[H]\) and \(\overline{\bm b}_O^{(\ell)}\) in~\eqref{eq:can-score} and~\eqref{eq:can-value}, and \(\overline{\bm W}_{\rm fc}^{(\ell)}\), \(\overline{\bm b}_{\rm fc}^{(\ell)}\), \(\overline{\bm W}_{\rm pr}^{(\ell)}\), \(\overline{\bm b}_{\rm pr}^{(\ell)}\) in~\eqref{eq:can-neuron};
\item \(\overline{\bm W}_U\) and \(\overline{\bm b}_U\) in~\eqref{eq:can-out}.
\end{itemize}
\end{definition}
We write \(F_{\bm\theta}\) for GPT-2 computed with the canonical parameters \(\bm\theta\) in place of the original parameters.
By the derivations above, \(F_{\bm\theta}(\bm X)=F(\bm X)\) for every input \(\bm X\).

\subsection{Attack Model}
\label{subsec:threat}
The attacker queries the model \(F\) of Definition~\ref{def:gpt2} as a black box.
\begin{itemize}
\item \emph{Queries.} The attacker controls the input after the embedding layer: it chooses a length \(N\le N_{\max}\) and the vector \(\bm x_t\in\mathbb R^d\) at each position \(t\in[N]\). It receives only the logits \(F(\bm X)\in\mathbb R^{V}\) at the last position \(N\), computed in float64.
\item \emph{Knowledge.} The attacker knows the sizes \(L,H,d,d_{\rm head},d_{\rm ffn},V\), the activation \(\phi\), and the LayerNorm constant \(\epsilon\).
\item \emph{Goal.} The attacker outputs \(\hat{\bm\theta}\), an estimate of the canonical parameters \(\bm\theta\) of Definition~\ref{def:canonical}.
\end{itemize}
Relabeling the heads within a block, or the neurons within a block, does not change \(F\).
We therefore match the heads and neurons of \(\hat{\bm\theta}\) to those of \(\bm\theta\) within each block, and report the largest relative error of a parameter of \(\hat{\bm\theta}\) after matching, and the relative output error \(\|F_{\hat{\bm\theta}}(\bm X)-F(\bm X)\|/\|F(\bm X)\|\) on test inputs \(\bm X\).

\section{Overview of the Attack}
\label{sec:overview}

Our key finding is that \emph{at a large input scale, every block of GPT-2 receives almost the same input as the first block}.
If every input vector is multiplied by a large number \(\lambda\), the output of one block barely changes what the next block reads, so the \(L\) blocks no longer act one after another but in parallel.
The depth of GPT-2 thus turns into width: the model behaves like one layer that contains all \(144\) heads and all \(36{,}864\) neurons.
We can therefore recover all heads and neurons at once, as for a model with one layer.
The only information lost is which block each head or neuron came from, and we recover it at the end.

This follows from the large-scale limit of LayerNorm.
Let the entries of \(\bm u\in\mathbb R^d\) have mean \(0\) and variance \(1\), that is, \(\bm\Pi\bm u=\bm u\) and \(\bm u^\top\bm u=d\), and let \(\bm r\in\mathbb R^d\) be a vector that does not grow with \(\lambda\).
Dividing the numerator and the square root in Definition~\ref{def:ln} by \(\lambda\) gives
\begin{equation}
\mathrm{LN}_0(\lambda\bm u+\bm r)=\frac{\bm\Pi(\lambda\bm u+\bm r)}{\sqrt{\|\bm\Pi(\lambda\bm u+\bm r)\|^2/d+\epsilon}}
=\frac{\bm u+\bm\Pi\bm r/\lambda}{\sqrt{\|\bm u+\bm\Pi\bm r/\lambda\|^2/d+\epsilon/\lambda^2}}.
\label{eq:ln-scale}
\end{equation}
As \(\lambda\to\infty\), both \(\bm r/\lambda\) and \(\epsilon/\lambda^2\) tend to \(0\), so~\eqref{eq:ln-scale} tends to \(\bm u/\sqrt{\|\bm u\|^2/d}=\bm u\), whatever \(\bm r\) is.

Now let the query be \(\bm x_t=\lambda\bm u_t\) for \(t\in[N]\).
The first block receives \(\lambda\bm u_t+\overline{\bm p}_t\), which is \(\lambda\bm u+\bm r\) with \(\bm u=\bm u_t\) and \(\bm r=\overline{\bm p}_t\).
By~\eqref{eq:ln-scale}, its LayerNorms output \(\bm u_t\) as \(\lambda\to\infty\), so its attention and MLP read \(\bm u_1,\ldots,\bm u_N\), and the output they add to the residual stream does not grow with \(\lambda\).
The second block therefore receives \(\lambda\bm u_t+\bm r\) with \(\bm r\) the position vector plus the output of the first block, and by~\eqref{eq:ln-scale} it also reads \(\bm u_1,\ldots,\bm u_N\).
The same holds for every later block.
Thus every block receives almost the same input as the first block, and the \(L\) blocks act as one layer.
Proposition~\ref{prop:flat} states this precisely.

\begin{proposition}[Flattening]
\label{prop:flat}
Let \(\bm\Pi\bm u_t=\bm u_t\) and \(\bm u_t^\top\bm u_t=d\) for \(t\in[N]\).
As \(\lambda\to\infty\),
\begin{equation}
F(\lambda\bm u_1,\ldots,\lambda\bm u_N)=\bm F_0+\frac1\lambda\,\bm F_1+\frac1{\lambda^2}\,\bm F_2+O(\lambda^{-3}),
\label{eq:flat}
\end{equation}
where:
\begin{enumerate}
\item[(i)] \(\bm F_0=\overline{\bm W}_U\bm u_N+\overline{\bm b}_U\);
\item[(ii)] \(\bm F_1=\overline{\bm W}_U\bigl(\bm\Pi-\frac1d\bm u_N\bm u_N^\top\bigr)\bm R\), where
\begin{equation}
\medmuskip=1.5mu\thickmuskip=3mu
\bm R=\underbrace{\sum_{\ell,h}\bm U_h^{(\ell)}\sum_{i\le N}\alpha^{(\ell)}_{h,i}\,\bm u_i}_{\text{all heads}}
+\underbrace{\sum_{\ell}\overline{\bm W}_{\rm pr}^{(\ell)}\phi\bigl(\overline{\bm W}_{\rm fc}^{(\ell)}\bm u_N+\overline{\bm b}_{\rm fc}^{(\ell)}\bigr)}_{\text{all neurons}}
+\underbrace{\overline{\bm p}_N+\sum_{\ell}\bigl(\overline{\bm b}_O^{(\ell)}+\overline{\bm b}_{\rm pr}^{(\ell)}\bigr)}_{\text{constants}},
\label{eq:R}
\end{equation}
with \(\alpha^{(\ell)}_{h,i}=\mathrm{softmax}_{i\le N}\bigl(\bm u_N^\top\bm W_h^{(\ell)}\bm u_i+\bm c_h^{(\ell)\top}\bm u_i\bigr)\);
\item[(iii)] in \(\bm F_2\), a head or neuron of block \(\ell\) responds to the outputs of blocks \(1,\ldots,\ell-1\) (a neuron also to the heads of block \(\ell\)) and not to those of later blocks, so \(\bm F_2\) can depend on the order of the blocks.
\end{enumerate}
\end{proposition}
\begin{proof}
See Appendix~\ref{app:flat}.
\end{proof}

\begin{figure}[t]
\centering
\includegraphics[width=\linewidth]{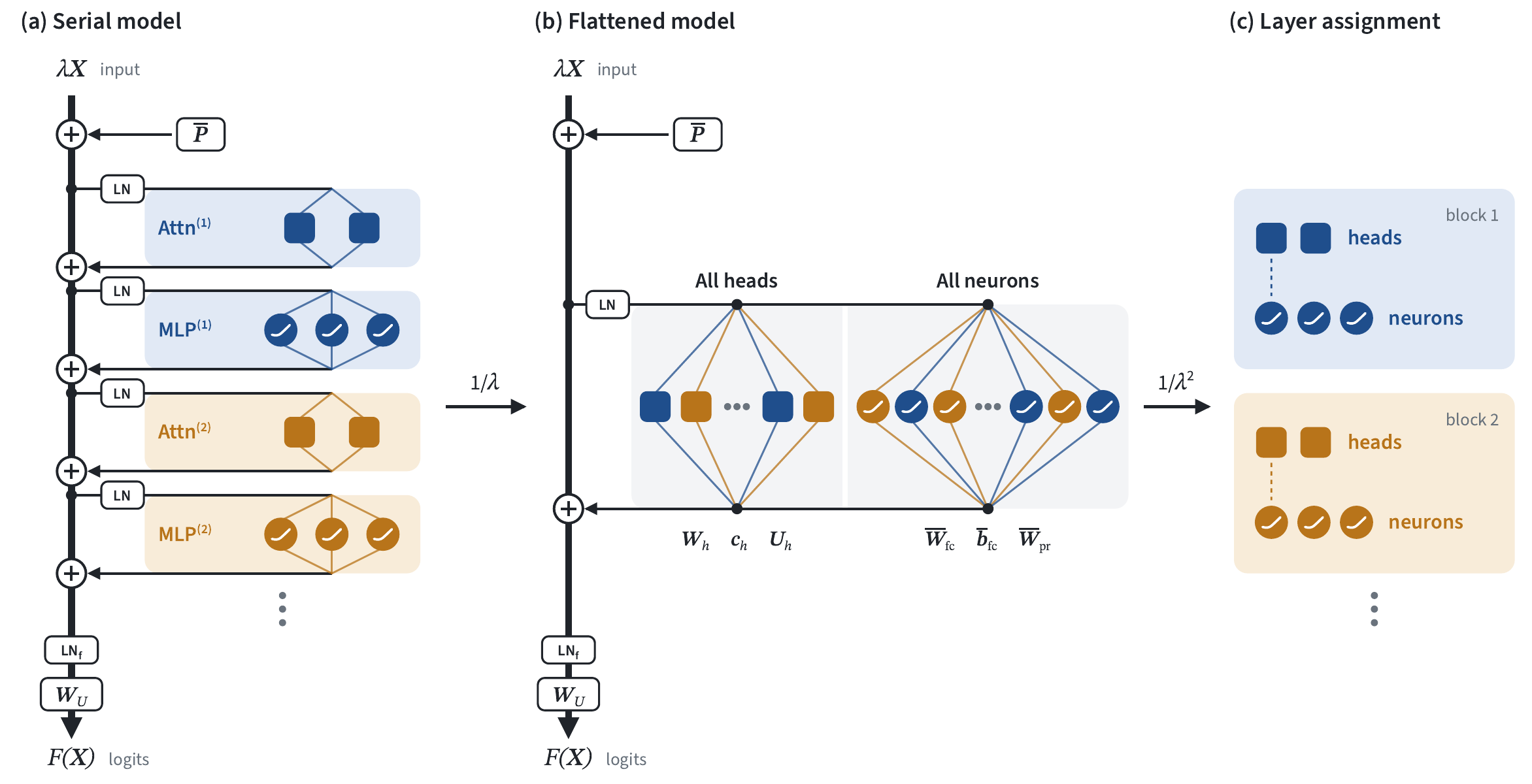}
\caption{(a) GPT-2 (Definition~\ref{def:gpt2}): each block reads the output of the previous one.
(b) The term \(\bm F_1\) of Proposition~\ref{prop:flat}: at a large input scale, every head and every neuron reads the input directly, as in a single layer, and their blocks are lost.
(c) The term \(\bm F_2\): a neuron of block \(\ell\) receives the outputs of the heads of blocks \(1,\ldots,\ell\) and not of later heads, which gives its block.}
\label{fig:overview}
\end{figure}

In \(\bm R\), every head reads \(\bm u_1,\ldots,\bm u_N\) and every neuron reads \(\bm u_N\), exactly as the heads and neurons of the first block do, and none of them reads the output of another.
So \(\bm F_1\) is the output of one layer that contains all heads and all neurons (Figure~\ref{fig:overview}(b)).
Exchanging two blocks does not change \(\bm R\), so \(\bm F_1\) cannot tell the blocks apart; by (iii), \(\bm F_2\) is the first coefficient that can distinguish their order (Figure~\ref{fig:overview}(c)).
The attack answers three questions in turn: how to obtain \(\bm F_0\), \(\bm F_1\), and \(\bm F_2\); how to split \(\bm R\) into the heads and neurons; and how to recover their blocks from \(\bm F_2\).

\paragraph{Isolating the terms.}
For fixed \(\bm u_1,\ldots,\bm u_N\), the outputs at large \(\lambda\) give \(\bm F_0\), \(\bm F_1\), and \(\bm F_2\) separately.
The term \(\bm F_0\) is affine in \(\bm u_N\), so \(d\) affinely independent \(\bm u_N\) give the output layer \(\overline{\bm W}_U\) and \(\overline{\bm b}_U\).
With \(\overline{\bm W}_U\) known, \(\bm F_1\) gives \(\bigl(\bm\Pi-\frac1d\bm u_N\bm u_N^\top\bigr)\bm R\), the part of \(\bm R\) orthogonal to \(\bm 1\) and \(\bm u_N\).

\paragraph{Splitting.}
By~\eqref{eq:R}, \(\bm R\) is a sum over all \(144\) heads, all \(36{,}864\) neurons, and the constants, and we recover each term from it.
\begin{itemize}
\item \emph{Heads} (Section~\ref{sec:attn}).
A head reads all of \(\bm u_1,\ldots,\bm u_N\), whereas a neuron reads only \(\bm u_N\).
If we keep \(\bm u_N\) fixed and change \(\bm u_1,\ldots,\bm u_{N-1}\), only the heads respond; from these responses we separate the heads and recover \(\bm W_h^{(\ell)}\), \(\bm c_h^{(\ell)}\), and \(\bm U_h^{(\ell)}\) of every head.
\item \emph{Neurons} (Section~\ref{sec:mlp}).
With one input vector (\(N=1\)), every attention weight is \(1\) and every head contributes \(\bm U_h^{(\ell)}\bm u_1\), which is linear in \(\bm u_1\).
The second derivatives of \(\bm R\) with respect to \(\bm u_1\) therefore come from the neurons, apart from a multiple of the identity contributed by the heads, and we recover every neuron from them.
\item \emph{Constants} (Section~\ref{sec:consts}).
The position vector \(\overline{\bm p}_N\) and the biases \(\overline{\bm b}_O^{(\ell)}\), \(\overline{\bm b}_{\rm pr}^{(\ell)}\) do not depend on the inputs, so \(\bm R\) contains only their sum.
Measuring this sum for every length \(N\) gives each \(\overline{\bm p}_N\) up to one common vector, the sum of all biases.
The \(2L\) biases are then fitted to the logits at finite \(\lambda\): each bias is read by different heads and neurons, so it changes the output in its own way.
\end{itemize}

\paragraph{Layer assignment.}
Splitting gives an unordered collection of heads and neurons. The first coefficient that can distinguish their block assignments is \(\bm F_2\).
We first assign the heads: swapping two earlier tokens \(\bm u_i\) and \(\bm u_j\) changes \(\bm F_2\), apart from a term of the position vectors, only through heads that read the outputs of heads in earlier blocks, and these changes give the block of every head (Section~\ref{sec:order}).
The heads then serve as a ruler for the neurons.
A neuron of block \(\ell_k\) reads the outputs of the heads of block \(\ell'\) if \(\ell'\le\ell_k\), and these heads read its output if \(\ell'>\ell_k\); so the unknown blocks enter \(\bm F_2\) linearly, through the indicators \([\ell'\le\ell_k]\), and follow from one least-squares problem (Section~\ref{sec:order}).
The size of the resulting output difference depends on the neuron and on the input.

\paragraph{Precision.}
The attacker can query only finite \(\lambda\), in float64.
The expansion~\eqref{eq:flat} is accurate only when \(\lambda\) is large compared with the outputs that the blocks add to the residual stream, and these outputs grow with the depth.
On the other hand, a too large \(\lambda\) makes \(\bm F_2/\lambda^2\) vanish in the rounding error of float64, so we choose \(\lambda\) between the two limits.
The estimates of all steps carry small errors, so we refine the heads and the neurons against responses that need no derivative, and fit the constants on the logits (Section~\ref{sec:practical}).

\section{Idealized Extraction Attack}
\label{sec:idealized}

We retain the input interface and recovery target of Section~\ref{subsec:threat} and idealize the arithmetic and the range of input scales. For a fixed input sequence \(\bm U\) of length \(N\le N_{\max}\), the attacker may choose any finite \(\lambda>0\), however large, and the oracle returns the exact real-valued logit vector \(F(\lambda\bm U)\) at the final position. As in Proposition~\ref{prop:flat}, each row \(\bm u_i^\top\) of \(\bm U\) satisfies \(\bm\Pi\bm u_i=\bm u_i\) and \(\|\bm u_i\|^2=d\).

\paragraph{Identifying the asymptotic coefficients.} Fix \(\bm U\) and vary only \(\lambda\). Write \(\bm F_j(\bm U)\) for the coefficient of \(\lambda^{-j}\) in~\eqref{eq:flat}. The leading coefficient is the limit of the logit vector. Each subsequent coefficient is the leading term of the remainder after the lower-order terms have been subtracted. Thus
\begin{equation}
\begin{aligned}
\bm F_0(\bm U) &= \lim_{\lambda\to\infty} F(\lambda\bm U),\\
\bm F_1(\bm U) &= \lim_{\lambda\to\infty} \lambda\bigl(F(\lambda\bm U)-\bm F_0(\bm U)\bigr),\\
\bm F_2(\bm U) &= \lim_{\lambda\to\infty} \lambda^2\bigl(F(\lambda\bm U)-\bm F_0(\bm U)-\lambda^{-1}\bm F_1(\bm U)\bigr).
\end{aligned}
\label{eq:ideal-coefficient-limits}
\end{equation}

By~\eqref{eq:ideal-coefficient-limits}, we may treat \(\bm F_0\), \(\bm F_1\), and \(\bm F_2\) as three derived oracles in the idealized analysis. Given an admissible sequence \(\bm U\), oracle \(\bm F_j\) returns the corresponding coefficient in logit space. We first identify the effective readout from \(\bm F_0\). We then examine the attention heads and MLP neurons through \(\bm F_1\), which retains their contributions as an unordered sum. The second-order coefficient \(\bm F_2\) supplies information about block membership. Finally, we return to the finite-scale response to distinguish position embeddings from sublayer biases.

\subsection{Recovering the Effective Readout from \(\bm F_0\)}
\label{subsec:readout}

Consider a single-position input \(\lambda\bm u^\top\). Its initial canonical residual state is \(\lambda\bm u+\overline{\bm p}_1\) by Definition~\ref{def:canonical}. For fixed \(L\), the blocks add a bounded residual update, so the final state has the form \(\lambda\bm u+O(1)\). Its normalized value converges to \(\bm u\) by~\eqref{eq:ln-scale}. Applying the canonical readout in~\eqref{eq:can-out} gives
\begin{equation}
\bm F_0(\bm u^\top)=\lim_{\lambda\to\infty}F(\lambda\bm u^\top)=\overline{\bm W}_U\bm u+\overline{\bm b}_U.
\label{eq:readout-limit}
\end{equation}

Equation~\eqref{eq:readout-limit} is an affine map restricted to the sphere of radius \(\sqrt d\) in \(\bm 1^\perp\). Its linear part is odd in \(\bm u\), and its constant part is even. Hence
\begin{align}
\frac{\bm F_0(\bm u^\top)-\bm F_0(-\bm u^\top)}{2} &= \overline{\bm W}_U\bm u, \label{eq:readout-difference}\\
\frac{\bm F_0(\bm u^\top)+\bm F_0(-\bm u^\top)}{2} &= \overline{\bm b}_U. \label{eq:readout-sum}
\end{align}
The admissible directions span \(\bm 1^\perp\), so~\eqref{eq:readout-difference} determines the action of \(\overline{\bm W}_U\) throughout that subspace. Its action along \(\bm 1\) is already fixed by the canonical parameterization: \(\overline{\bm W}_U=\bm W_U\bm\Gamma_f\bm\Pi\) implies \(\overline{\bm W}_U\bm 1=\bm 0\). Thus, for any orthonormal basis \(\{\bm e_i\}_{i=1}^{d-1}\) of \(\bm 1^\perp\),
\begin{equation}
\overline{\bm W}_U=\overline{\bm W}_U\bm\Pi=\sum_{i=1}^{d-1}\bigl(\overline{\bm W}_U\bm e_i\bigr)\bm e_i^\top.
\label{eq:readout-recovery}
\end{equation}
Together, Eqs.~\eqref{eq:readout-difference}--\eqref{eq:readout-recovery} identify the effective readout matrix and bias.

\paragraph{The observable residual update.} For GPT-2 small, \(V=50{,}257\) and \(d=768\). We assume that \(\overline{\bm W}_U\) is injective on \(\bm 1^\perp\). By~\eqref{eq:can-out}, a sufficient condition is that the vocabulary vectors span \(\mathbb R^d\) and every entry of \(\bm\gamma_f\) is nonzero. For an admissible direction \(\bm u\), define
\begin{equation}
\bm D_{\bm u}:=\bm\Pi-\frac{1}{d}\bm u\bm u^\top.
\label{eq:ideal-tangent-projection}
\end{equation}
This is the orthogonal projector onto the subspace perpendicular to both \(\bm 1\) and \(\bm u\). By Proposition~\ref{prop:flat}(ii), the first-order coefficient is \(\bm F_1(\bm U)=\overline{\bm W}_U\bm D_{\bm u_N}\bm R(\bm U)\). Since \(\bm D_{\bm u_N}\bm R(\bm U)\in\bm 1^\perp\), the injectivity assumption gives
\begin{equation}
\bm R_\perp(\bm U):=\overline{\bm W}_U^{+}\bm F_1(\bm U)=\bm D_{\bm u_N}\bm R(\bm U).
\label{eq:observable-residual}
\end{equation}

\subsection{Recovering the Attention Heads from \(\bm F_1\)}
\label{sec:attn}

By~\eqref{eq:observable-residual}, the first-order coefficient determines the projected residual response \(\bm R_\perp(\bm U)=\bm D_{\bm u_N}\bm R(\bm U)\). Section~\ref{subsec:canonical} associates each attention head with a canonical triple consisting of the score parameters in~\eqref{eq:can-score} and the value--output map in~\eqref{eq:can-value}. Let \(G=LH\) denote the total number of heads, so that \(G=144\) for GPT-2 small. We show how, under the stated nondegeneracy conditions, the first-order response determines the unordered collection \(\{(\bm W_g,\bm c_g,\bm U_g)\}_{g=1}^{G}\). Algorithm~\ref{alg:attn-heads} summarizes the recovery procedure. The index \(g\) must associate each score pair with its own value--output map; the assignment of these triples to blocks is deferred to Section~\ref{sec:order}.

\subsubsection{Isolating the attention contribution.}
Let the final input direction \(\bm q\in\bm 1^\perp\) and the repeated input direction \(\bm k=\bm q+\bm\delta\in\bm 1^\perp\) satisfy \(\|\bm q\|^2=\|\bm k\|^2=d\). For positive integers \(a,b\) with \(a+b\le N_{\max}\), let \(\bm U_{a,b}(\bm q,\bm\delta)\) consist of \(a\) rows equal to \(\bm k^\top\) followed by \(b\) rows equal to \(\bm q^\top\), and let \(\bm U_{0,a+b}(\bm q)\) consist of \(a+b\) rows equal to \(\bm q^\top\). Having the same length \(N=a+b\) gives both sequences the same final position vector \(\overline{\bm p}_{a+b}\); having the same final direction \(\bm q\) evaluates every final-position MLP in~\eqref{eq:R} at the same vector \(\bm q\) and applies the same outer projector \(\bm D_{\bm q}=\bm\Pi-\frac1d\bm q\bm q^\top\). The MLP contributions, \(\overline{\bm p}_{a+b}\), and all sublayer biases therefore cancel in the first-order difference. By~\eqref{eq:can-alpha}, head \(g\) assigns score difference \(s_g(\bm q,\bm\delta):=(\bm W_g^\top\bm q+\bm c_g)^\top\bm\delta\) to each copy of \(\bm k\) over \(\bm q\), giving total weight \(\sigma\bigl(s_g(\bm q,\bm\delta)+\ln(a/b)\bigr)\) to \(\bm k\), where \(\sigma(z)=(1+e^{-z})^{-1}\). Subtracting the two responses isolates the \(G\)-head mixture
\begin{equation}
\begin{aligned}
\bm\Delta_{a:b}(\bm q,\bm\delta)
&:=\bm R_\perp\bigl(\bm U_{a,b}(\bm q,\bm\delta)\bigr)-\bm R_\perp\bigl(\bm U_{0,a+b}(\bm q)\bigr)\\
&=\bm D_{\bm q}\sum_{g=1}^{G}\sigma\Bigl(s_g(\bm q,\bm\delta)+\ln\frac{a}{b}\Bigr)\,\bm U_g\bm\delta .
\end{aligned}
\label{eq:attn-prefix-contrast}
\end{equation}
Holding \(\bm\delta\) fixed fixes each head's unprojected vector \(\bm U_g\bm\delta\), although its observed projection \(\bm D_{\bm q}\bm U_g\bm\delta\) in~\eqref{eq:attn-prefix-contrast} still varies with \(\bm q\).

\subsubsection{Separating the heads at a reference displacement.}
Fix a nonzero reference chord \(\bm\delta_0\) (\(0<\|\bm\delta_0\|<2\sqrt d\)), and write \(\bm v_g=\bm U_g\bm\delta_0\); our first objective is to recover these \(G\) vectors at \(\bm\delta_0\). Write \(\bm 1^\perp=\mathcal S\oplus\mathcal S^\perp\), where \(\mathcal S^\perp\) denotes the orthogonal complement of \(\mathcal S\) within \(\bm 1^\perp\). Choose the dimensions so that \(\dim\mathcal S\ge G+3\) and \(\dim\mathcal S^\perp\ge G\) (e.g., \(256\) and \(511\) for GPT-2 small). For \(\bm\delta_0\in\mathcal S\), the admissible final directions form the set
\[
\mathcal Q(\bm\delta_0)
=\bigl\{\bm q\in\mathcal S:\ \|\bm q\|^2=\|\bm q+\bm\delta_0\|^2=d\bigr\}.
\] Because \(\bm\Pi_{\mathcal S^\perp}\bm q=\bm 0\) for \(\bm q\in\mathcal S\), projecting~\eqref{eq:attn-prefix-contrast} onto \(\mathcal S^\perp\) removes \(-\frac1d\bm q\bm q^\top\):
\begin{equation}
\begin{aligned}
\bm y_{a:b}(\bm q)
&:=\bm\Pi_{\mathcal S^\perp}\bm\Delta_{a:b}(\bm q,\bm\delta_0)\\
&=\sum_{g=1}^{G}\sigma\Bigl(s_g(\bm q,\bm\delta_0)+\ln\frac{a}{b}\Bigr)\,\bm\Pi_{\mathcal S^\perp}\bm v_g .
\end{aligned}
\label{eq:attn-anchor-proj}
\end{equation}
Differentiating \(\bm y_{1:1}(\bm q)\) at two centers \(\bm q_{\star}^{(1)},\bm q_{\star}^{(2)}\in\mathcal Q(\bm\delta_0)\) along a common \((\ge G)\)-dimensional tangent subspace in \(\mathcal S\cap\{\bm\delta_0,\bm q_{\star}^{(1)},\bm q_{\star}^{(2)}\}^\perp\) gives
\[
\bm J_m=\widetilde{\bm V}\,\mathrm{diag}\bigl(\sigma'(s_g(\bm q_{\star}^{(m)},\bm\delta_0))\bigr)\,\bm B^\top,\qquad m=1,2.
\]
Column \(g\) of \(\bm B\) gives the directional derivatives of the scalar score \(s_g(\cdot,\bm\delta_0)\) in a fixed orthonormal basis of the common tangent subspace, and the projected value vectors form the columns of \(\widetilde{\bm V}=[\bm\Pi_{\mathcal S^\perp}\bm v_1,\ldots,\bm\Pi_{\mathcal S^\perp}\bm v_G]\). When \(\widetilde{\bm V}\) and \(\bm B\) have rank \(G\) and the ratios of the corresponding diagonal entries at the two centers are pairwise distinct, the eigenspaces of \(\bm J_2\bm J_1^+\) determine the one-dimensional \emph{direction} of each projected vector \(\bm\Pi_{\mathcal S^\perp}\bm v_g\) in \(\mathcal S^\perp\).

Fixing the scales requires comparing two repetition ratios. Choose a nonzero representative \(\bm u_g=\gamma_g^{-1}\bm\Pi_{\mathcal S^\perp}\bm v_g\) on each recovered line; applying row \(g\) of \([\bm u_1,\ldots,\bm u_G]^+\) to both \(\bm y_{1:1}(\bm q)\) and \(\bm y_{2:1}(\bm q)\) extracts \(\tilde p(\bm q)=\gamma_g p_g(\bm q)\) and \(\tilde r(\bm q)=\gamma_g r_g(\bm q)\) for the \emph{same} head with the \emph{same} unknown scalar \(\gamma_g\), where \(p_g=\sigma(s_g)\) and \(r_g=\sigma(s_g+\ln 2)\), which equals \(2p_g/(1+p_g)\). Because \(p_g\) and \(r_g\) satisfy
\begin{equation}
p_g\,r_g = 2p_g - r_g ,
\label{eq:odds-identity}
\end{equation}
whose left- and right-hand sides are quadratic and linear in \(\gamma_g^{-1}\), nonvanishing of \(2\tilde p-\tilde r\) across the \(n>G\) queries used for radial completion \(\bm q^{(1)},\ldots,\bm q^{(n)}\in\mathcal Q(\bm\delta_0)\) uniquely fixes \(\gamma_g\) and thus determines the exact gate matrix \(\bm P_{\mathrm{gate}}\in\mathbb R^{n\times G}\) with \((\bm P_{\mathrm{gate}})_{m,g}=p_g(\bm q^{(m)})\).

It remains to complete \(\bm\Pi_{\mathcal S^\perp}\bm v_g\) to the full vector \(\bm v_g\in\bm 1^\perp\). Before projection onto \(\mathcal S^\perp\), the contrasts satisfy \(\bm\Delta_{1:1}(\bm q^{(m)},\bm\delta_0)=\sum_{g=1}^G (\bm P_{\mathrm{gate}})_{m,g}\bm v_g-\alpha_m\bm q^{(m)}\). Stacking the contrasts by row gives
\[
\begin{aligned}
\bm\Delta+\mathrm{diag}(\bm\alpha)\bm Q &= \bm P_{\mathrm{gate}}\bm V,\\
\bm Q_{m,:} &= (\bm q^{(m)})^\top,\qquad
\bm V_{g,:} = \bm v_g^\top .
\end{aligned}
\] Left multiplication by \(\bm\Pi_{\bm P_{\mathrm{gate}}}^\perp:=\bm I_n-\bm P_{\mathrm{gate}}\bm P_{\mathrm{gate}}^+\) eliminates \(\bm V\), giving
\[
\bm\Pi_{\bm P_{\mathrm{gate}}}^\perp\,\mathrm{diag}(\bm\alpha)\,\bm Q
=-\bm\Pi_{\bm P_{\mathrm{gate}}}^\perp\bm\Delta .
\] If \(n=G\) and the gate matrix has full rank, this projector vanishes and the radial equations give no information about \(\bm\alpha\). For \(n>G\), whenever \(\mathrm{rank}(\bm P_{\mathrm{gate}})=G\) and the \(n\times n\) matrix \(\bm\Pi_{\bm P_{\mathrm{gate}}}^\perp\odot(\bm Q\bm Q^\top)\) is nonsingular, \(\bm\alpha\) is uniquely determined and \(\bm V=\bm P_{\mathrm{gate}}^+(\bm\Delta+\mathrm{diag}(\bm\alpha)\bm Q)\) recovers the unordered collection \(\{\bm v_g\}_{g=1}^{G}\). Choose an arbitrary ordering of this collection and retain it throughout the remainder of the subsection; each label \(g\in[G]\) now identifies a specific head through \(\bm v_g=\bm U_g\bm\delta_0\).

\subsubsection{Recovering the value--output maps with consistent head labels.}
Extending a reference vector to a linear map requires assigning its images at other displacements to the same head. Let \(\bm\delta_1,\ldots,\bm\delta_{d-1}\) be a basis of \(\bm 1^\perp\) with \(\|\bm\delta_i\|,\|\bm\delta_i+\bm\delta_0\|<2\sqrt d\), and for each \(i\) define
\begin{equation}
\begin{aligned}
\mathcal W_{i,0}&=\operatorname{span}\{\bm U_g\bm\delta_i:g\in[G]\},
\\
\mathcal W_{i,1}&=\operatorname{span}\{\bm U_g(\bm\delta_i+\bm\delta_0):g\in[G]\}.
\end{aligned}
\label{eq:attn-value-spaces}
\end{equation}
Determining either subspace requires no head-by-head unmixing: at \(\bm\delta\in\{\bm\delta_i,\bm\delta_i+\bm\delta_0\}\), querying \(m\) spherical points \(\bm q^{(1)},\ldots,\bm q^{(m)}\) with \(G<m\le d-1-G\) (so \(\mathcal Q:=\operatorname{span}\{\bm q^{(1)},\ldots,\bm q^{(m)}\}\) has \(\dim(\bm 1^\perp\cap\mathcal Q^\perp)\ge G\)) and projecting \(\bm\Delta_{1:1}(\bm q^{(r)},\bm\delta)\) onto \(\mathcal Q^\perp\) yields \(\operatorname{col}(\bm P_{\mathrm{gate}}(\bm\delta))\) whenever \(\bm P_{\mathrm{gate}}(\bm\delta)\) and the \(\mathcal Q^\perp\)-projected value vectors have rank \(G\); solving the same radial system \(\bm\Pi_{\bm P_{\mathrm{gate}}(\bm\delta)}^\perp\mathrm{diag}(\bm\alpha)\bm Q=-\bm\Pi_{\bm P_{\mathrm{gate}}(\bm\delta)}^\perp\bm\Delta\) with the same nonsingularity condition at this displacement recovers \(\operatorname{row}(\bm\Delta+\mathrm{diag}(\bm\alpha)\bm Q)=\operatorname{span}\{\bm U_g\bm\delta:g\in[G]\}\).

Linearity of \(\bm U_g\) gives a decomposition of the already labeled vector \(\bm v_g\) for every basis direction:
\begin{equation}
\bm v_g
=\underbrace{\bm U_g(\bm\delta_i+\bm\delta_0)}_{\in\mathcal W_{i,1}}
-\underbrace{\bm U_g\bm\delta_i}_{\in\mathcal W_{i,0}}.
\label{eq:attn-reference-decomposition}
\end{equation}
If \(\mathcal W_{i,0}\cap\mathcal W_{i,1}=\{\bm 0\}\) (which is dimensionally permitted when \(2G\le d-1\), i.e., \(288\le 767\) for GPT-2 small), this decomposition is unique: indeed, \(\bm v_g=\bm w_1-\bm w_0=\bm w'_1-\bm w'_0\) implies \(\bm w_1-\bm w'_1=\bm w_0-\bm w'_0\in\mathcal W_{i,0}\cap\mathcal W_{i,1}=\{\bm 0\}\). Thus the component in \(\mathcal W_{i,0}\) uniquely specifies \(\bm U_g\bm\delta_i\) for the particular head labeled by \(\bm v_g\). When \(\mathcal W_{i,0}\cap\mathcal W_{i,1}=\{\bm 0\}\) holds for every \(i\in[d-1]\), these images determine \(\bm U_g\) on a basis of \(\bm 1^\perp\) with a consistent head label, and the canonical constraint \(\bm U_g\bm 1=\bm 0\) from~\eqref{eq:can-value} fixes the entire matrix \(\bm U_g\).

\subsubsection{Recovering the score parameters for each head.}
Once the value--output maps have fixed labels, the score of a head can be associated with the same label through its coefficient in~\eqref{eq:attn-prefix-contrast}. At \(a=b=1\), an admissible pair \((\bm q,\bm\delta)\) gives
\[
\bm\Delta_{1:1}(\bm q,\bm\delta)
=\sum_{g=1}^G\sigma\bigl(s_g(\bm q,\bm\delta)\bigr)\,\bm D_{\bm q}\bm U_g\bm\delta .
\]
All vectors \(\bm D_{\bm q}\bm U_g\bm\delta\in\operatorname{im}(\bm D_{\bm q})\) now carry known labels (\(G\le d-2\)). Whenever these \(G\) vectors are linearly independent, their coefficients \(\sigma(s_g(\bm q,\bm\delta))\) are unique, and strict monotonicity of \(\sigma\) uniquely determines the labeled scalar score \(s_g(\bm q,\bm\delta)\) for that pair.

It remains to specify when these labeled scalar scores determine the canonical score parameters. By~\eqref{eq:can-score}, \(s_g(\bm q,\bm\delta)=(\bm W_g^\top\bm q+\bm c_g)^\top\bm\delta\), where \(\bm W_g^\top\bm q+\bm c_g\in\bm 1^\perp\). For a fixed \(\bm q\), the observed scores therefore determine \(\bm W_g^\top\bm q+\bm c_g\) whenever the admissible chords \(\bm\delta\) satisfying the preceding independence condition span \(\bm 1^\perp\). If this holds at \(d\) affinely independent final directions \(\bm q\in\bm 1^\perp\), the values of the affine map \(\bm q\mapsto\bm W_g^\top\bm q+\bm c_g\) uniquely determine its linear part on \(\bm 1^\perp\) and its offset \(\bm c_g\), while the canonical constraint \(\bm W_g^\top\bm 1=\bm 0\) fixes its action on the remaining direction. Under the stated conditions, \(\bm F_1\) thus determines all \(G\) canonical triples \(\{(\bm W_g,\bm c_g,\bm U_g)\}_{g=1}^G\) up to a common permutation of the head index. Their sum in~\eqref{eq:R} is invariant under this permutation. Section~\ref{sec:mlp} uses this sum to determine the signs of the neurons, before Section~\ref{sec:order} assigns the heads to blocks.

\ifcsname c@algorithm\endcsname\else\newcounter{algorithm}\fi
\begin{figure}[tbp]
\refstepcounter{algorithm}\label{alg:attn-heads}
\addcontentsline{loa}{algorithm}{\protect\numberline{\thealgorithm}Recovering All Canonical Attention Heads from \(\bm F_1\)}
\centering
\begin{minipage}{\linewidth}
\fontsize{10}{11.6}\selectfont
\setlength{\parindent}{0pt}
\hrule height .7pt\smallskip
\textbf{Algorithm \thealgorithm}\enspace Recovering All Canonical Attention Heads from \(\bm F_1\)\par
\smallskip\hrule height .4pt\smallskip
\textbf{Input:} First-order coefficient oracle \(\bm F_1\), effective readout \(\hat{\overline{\bm W}}_U\), hidden dimension \(d\), head count \(G=LH\).\par
\textbf{Output:} Unordered canonical head triples \(\{(\hat{\bm W}_g,\hat{\bm c}_g,\hat{\bm U}_g)\}_{g=1}^G\).\par
\textit{Assumptions.} The rank, distinctness, and spanning conditions of Section~\ref{sec:attn} hold. Radial completion is unique at each displacement used, and the paired value subspaces have trivial intersection.\par
\begin{enumerate}
\raggedright
\setlength{\itemsep}{0.65pt}\setlength{\parsep}{0pt}\setlength{\parskip}{0pt}
\newcommand{\attncont}{\par\nobreak\noindent\hspace*{0.8em}\ignorespaces}
\renewcommand{\labelenumi}{\arabic{enumi}:}
\item Define \(\bm R_\perp(\bm U)\gets\hat{\overline{\bm W}}_U^+\bm F_1(\bm U)\) and \(\bm\Delta_{a:b}\) by~\eqref{eq:attn-prefix-contrast}.
\item Choose \(\bm1^\perp=\mathcal S\oplus\mathcal S^\perp\), \(\bm\delta_0\in\mathcal S\), centers \(\bm q_\star^{(1)},\bm q_\star^{(2)}\), and \(n>G\) samples \(\bm q^{(1)},\ldots,\bm q^{(n)}\) in \(\mathcal Q(\bm\delta_0)\).
\item Measure \(\bm J_1,\bm J_2\), the directional derivatives of \(\bm y_{1:1}\) in~\eqref{eq:attn-anchor-proj} at the two centers.
\item Let \(\bm u_1,\ldots,\bm u_G\) be the eigenvectors of \(\bm J_2\bm J_1^+\) for its nonzero eigenvalues. Set \(\bm L\gets[\bm u_1,\ldots,\bm u_G]^+\).
\item \textbf{For} \(m\in[n]\), set \(\bm\Delta_{m,:}\gets\bm\Delta_{1:1}(\bm q^{(m)},\bm\delta_0)^\top\),\attncont \(\bm y_{1,m}\gets\bm\Pi_{\mathcal S^\perp}\bm\Delta_{m,:}^\top\), and \(\bm y_{2,m}\gets\bm y_{2:1}(\bm q^{(m)})\).
\item \textbf{For} \(g\in[G]\), set \(\tilde p_m\gets(\bm L\bm y_{1,m})_g\), \(\tilde r_m\gets(\bm L\bm y_{2,m})_g\) for \(m\in[n]\).
\item[] \(\gamma_g\gets\tilde p_1\tilde r_1/(2\tilde p_1-\tilde r_1)\) by~\eqref{eq:odds-identity}, \(\quad(\bm P_{\mathrm{gate}})_{:,g}\gets(\tilde p_1,\ldots,\tilde p_n)^\top/\gamma_g\).
\item Stack \(\bm Q_{m,:}\gets(\bm q^{(m)})^\top\). Set \(\bm\Pi_{\bm P_{\mathrm{gate}}}^\perp\gets\bm I_n-\bm P_{\mathrm{gate}}\bm P_{\mathrm{gate}}^+\).\attncont Solve \(\bm\Pi_{\bm P_{\mathrm{gate}}}^\perp\operatorname{diag}(\bm\alpha)\bm Q=-\bm\Pi_{\bm P_{\mathrm{gate}}}^\perp\bm\Delta\).
\item Set \(\bm V\gets\bm P_{\mathrm{gate}}^+(\bm\Delta+\operatorname{diag}(\bm\alpha)\bm Q)\). Fix labels by \(\hat{\bm v}_g\gets\bm V_{g,:}^\top\).
\item Choose a basis \(\bm D_{\rm bas}=[\bm\delta_1,\ldots,\bm\delta_{d-1}]\) of \(\bm1^\perp\) with \(\|\bm\delta_i\|,\|\bm\delta_i+\bm\delta_0\|<2\sqrt d\).
\item \textbf{For each} basis direction \(i\) and each \(\bm\delta\in\{\bm\delta_i,\bm\delta_i+\bm\delta_0\}\):
\item[] At \(G<m\le d-1-G\) spherical points \(\tilde{\bm q}^{(r)}\), set \(\bm\Delta'_{r,:}\gets\bm\Delta_{1:1}(\tilde{\bm q}^{(r)},\bm\delta)^\top\).
\item[] Project the rows onto \(\operatorname{span}\{\tilde{\bm q}^{(r)}:r\in[m]\}^\perp\) for \(\operatorname{col}(\bm P_{\mathrm{gate}}(\bm\delta))\), and solve for \(\tilde{\bm\alpha}\).
\item[] Take the columns of \(\bm E_{\bm\delta}\) to span \(\operatorname{row}(\bm\Delta'+\operatorname{diag}(\tilde{\bm\alpha})\widetilde{\bm Q})\) in~\eqref{eq:attn-value-spaces}.
\item \textbf{For each} \(i,g\), solve \(\bm E_{\bm\delta_i+\bm\delta_0}\bm\eta_1-\bm E_{\bm\delta_i}\bm\eta_0=\hat{\bm v}_g\) by~\eqref{eq:attn-reference-decomposition}.\attncont Set \(\bm z_{g,i}\gets\bm E_{\bm\delta_i}\bm\eta_0\).
\item Set \(\hat{\bm U}_g\gets[\bm z_{g,1},\ldots,\bm z_{g,d-1}]\bm D_{\rm bas}^+\) for each \(g\).
\item Choose \(d\) affinely independent spherical directions \(\bar{\bm q}_1,\ldots,\bar{\bm q}_d\in\bm1^\perp\).
\item \textbf{For each} \(r\), choose spanning chords \(\bm\delta_{r,j}\) such that \(\bm A_{r,j}=[\bm D_{\bar{\bm q}_r}\hat{\bm U}_g\bm\delta_{r,j}]_{g=1}^G\) has rank \(G\) for each \(j\).
\item[] For each \(j\), solve \(\bm A_{r,j}\bm p_{r,j}=\bm\Delta_{1:1}(\bar{\bm q}_r,\bm\delta_{r,j})\).\attncont Set \(s_{g,r,j}\gets\ln\!\bigl(p_{r,j,g}/(1-p_{r,j,g})\bigr)\).
\item[] For each \(g\), set \(\bm f_{g,r}\gets([\bm\delta_{r,1},\ldots,\bm\delta_{r,d-1}]^+)^\top(s_{g,r,1},\ldots,s_{g,r,d-1})^\top\).
\item Stack \(\overline{\bm Q}\gets[\bar{\bm q}_2-\bar{\bm q}_1,\ldots,\bar{\bm q}_d-\bar{\bm q}_1]\) and\attncont \(\Delta\bm M_g\gets[\bm f_{g,2}-\bm f_{g,1},\ldots,\bm f_{g,d}-\bm f_{g,1}]\).
\item For each \(g\), set \(\hat{\bm W}_g\gets(\Delta\bm M_g\,\overline{\bm Q}^{+})^\top\) and \(\hat{\bm c}_g\gets\bm f_{g,1}-\hat{\bm W}_g^\top\bar{\bm q}_1\).
\item \textbf{return} \(\{(\hat{\bm W}_g,\hat{\bm c}_g,\hat{\bm U}_g)\}_{g=1}^G\).
\end{enumerate}
\hrule height .4pt
\end{minipage}
\end{figure}
\subsection{Recovering the MLP Neurons from \texorpdfstring{\(\bm F_1\)}{F1}}
\label{sec:mlp}

This section recovers the input weights, the biases and the output weights of all MLP neurons from the projected residual update \(\bm R_\perp\) of Section~\ref{subsec:readout}, using inputs of length one.
The attack has four steps.
First, the window Hessians of the scalar observations eliminate the constant term and reduce the head contribution to a multiple of the identity.
Second, the input weight of every neuron is extracted from this sum, up to a scalar.
Third, the scale and the bias of every neuron are recovered, up to a sign.
Fourth, a linear solve gives the output weights, and the heads of Section~\ref{sec:attn} then give the signs.
The neurons come out without their blocks, and Section~\ref{sec:order} recovers them.

\subsubsection{Isolating the MLP sum by second derivatives.}
\paragraph{Single-position response.}
Let \(N=1\) and write \(\bm u\) for \(\bm u_1\).
With one position every attention weight is \(1\), and the vector \(\bm R\) of~\eqref{eq:R} becomes
\begin{equation}
  \bm R(\bm u)=
  \underbrace{\sum_{\ell=1}^{L}\sum_{h=1}^{H}\bm U_h^{(\ell)}\bm u}_{\text{all heads}}
  +\underbrace{\sum_{\ell=1}^{L}\overline{\bm W}_{\rm pr}^{(\ell)}
    \phi\bigl(\overline{\bm W}_{\rm fc}^{(\ell)}\bm u+\overline{\bm b}_{\rm fc}^{(\ell)}\bigr)}_{\text{all neurons}}
  +\underbrace{\overline{\bm p}_1+\sum_{\ell=1}^{L}\bigl(\overline{\bm b}_O^{(\ell)}+\overline{\bm b}_{\rm pr}^{(\ell)}\bigr)}_{\text{constants}}.
  \label{eq:mlp-R}
\end{equation}
Each head is a linear map of \(\bm u\), the constants do not depend on \(\bm u\), and only the neurons are nonlinear in \(\bm u\).
Second derivatives in \(\bm u\) therefore remove the constants.
They also reduce the heads to a multiple of the identity matrix, as Lemma~\ref{lem:mlp-hess} shows.

\paragraph{Moving the input and reading the output.}
\begin{figure}[t]
  \centering
  \definecolor{deepblue}{RGB}{31,73,125}\definecolor{ochre}{RGB}{204,121,22}
  \begin{tikzpicture}[>=Stealth,line cap=round,line join=round,
      lab/.style={font=\small},vec/.style={->,line width=0.9pt}]
    \begin{scope}
      \fill[gray!10] (-1.7,-0.55) -- (1.5,-0.55) -- (1.9,0.55) -- (-1.3,0.55) -- cycle;
      \draw[gray!45,line width=0.4pt] (-1.7,-0.55) -- (1.5,-0.55) -- (1.9,0.55) -- (-1.3,0.55) -- cycle;
      \draw[deepblue,line width=1.6pt] (0,0) ellipse (1.35 and 0.38);
      \draw[vec,black] (0,0) -- (0,1.25) node[above,lab] {\(\bm 1\)};
      \draw[gray!60,line width=0.4pt] (0,0) -- (0.62,-0.34);
      \fill (0,0) circle (0.9pt);
      \fill (0.62,-0.34) circle (1.6pt) node[below,lab,yshift=-1pt] {\(\bm u\)};
      \draw[->,line width=0.9pt,gray!70!black] (0.82,-0.30) arc[start angle=-62,end angle=-25,x radius=1.35,y radius=0.38];
      \node[lab,gray!60!black] at (1.45,0.33) {\(\bm 1^\perp\)};
      \node[lab] at (0,-1.55) {(a)};
    \end{scope}
    \begin{scope}[xshift=4.3cm]
      \shade[inner color=white,outer color=gray!22] (0,0) circle (1.2);
      \draw[gray!55,line width=0.5pt] (0,0) circle (1.2);
      \fill[deepblue!8,opacity=0.85] (0,0) ellipse (1.65 and 0.5);
      \draw[deepblue!35,line width=0.4pt] (0,0) ellipse (1.65 and 0.5);
      \draw[deepblue,line width=1.0pt,dashed] (1.2,0) arc[start angle=0,end angle=180,x radius=1.2,y radius=0.36];
      \draw[deepblue,line width=1.6pt] (-1.2,0) arc[start angle=180,end angle=360,x radius=1.2,y radius=0.36];
      \coordinate (o) at ({1.2*cos(-50)},{0.36*sin(-50)});
      \draw[gray!60,line width=0.4pt] (0,0) -- (o);
      \draw[vec,gray!70!black] (o) -- ++({0.9*0.96},{0.9*0.28});
      \fill (o) circle (1.6pt) node[below left,lab,xshift=1pt] {\(\bm o\)};
      \draw[vec,ochre,line width=1.2pt] (0,0) -- (0,1.05) node[above,lab] {\(\bm r\)};
      \draw[ochre,line width=0.4pt] (0,0.16) -- (0.13,0.12) -- (0.13,-0.04);
      \fill (0,0) circle (0.9pt);
      \node[lab] at (0,-1.55) {(b)};
    \end{scope}
    \begin{scope}[xshift=8.1cm]
      \draw[deepblue,line width=1.6pt] (0,0) circle (1.1);
      \coordinate (O) at (0,1.1);
      \coordinate (P) at (1.45,1.1);
      \coordinate (Q) at ({1.1*cos(37.18)},{1.1*sin(37.18)});
      \draw[gray!60,line width=0.4pt] (0,0) -- (O);
      \draw[gray!60,line width=0.4pt,dashed] (Q) -- (0,0);
      \node[lab,gray!60!black,left] at (0,0.55) {\(\sqrt d\)};
      \draw[vec,gray!70!black,shorten >=1.5pt] (O) -- node[above,lab,xshift=-4pt] {\(\bm E\bm\xi\)} (P);
      \draw[->,ochre,line width=1.2pt,shorten <=2pt,shorten >=2pt] (P) -- (Q);
      \fill (0,0) circle (0.9pt);
      \fill (O) circle (1.6pt) node[above left,lab] {\(\bm o\)};
      \fill (P) circle (1.6pt) node[above,lab,xshift=6pt] {\(\bm o+\bm E\bm\xi\)};
      \fill (Q) circle (1.6pt) node[right,lab,xshift=2pt,yshift=-4pt] {\(\bm o(\bm\xi)\)};
      \node[lab] at (0,-1.55) {(c)};
    \end{scope}
  \end{tikzpicture}
  \caption{
    (a) Where the inputs live, drawn for \(d=3\).
    The inputs lie in the plane \(\bm 1^\perp\) with normal \(\bm 1\), on the circle of radius \(\sqrt d\), and an input can only move along this circle.
    (b) Where we move and where we read, drawn inside \(\bm 1^\perp\) for \(d=4\), where the inputs form a sphere.
    The shaded plane is spanned by the base point \(\bm o\) and a moving direction (straight arrow); the inputs we use stay on the circle where this plane meets the sphere.
    The output is read along the normal \(\bm r\) of this plane, which is perpendicular to every input on the circle.
    (c) The shaded plane of (b), seen along \(\bm r\): a straight step from the base point \(\bm o\) leaves the sphere, and scaling it back to length \(\sqrt d\) gives the input \(\bm o(\bm\xi)\).
  }
  \label{fig:mlp-window}
\end{figure}
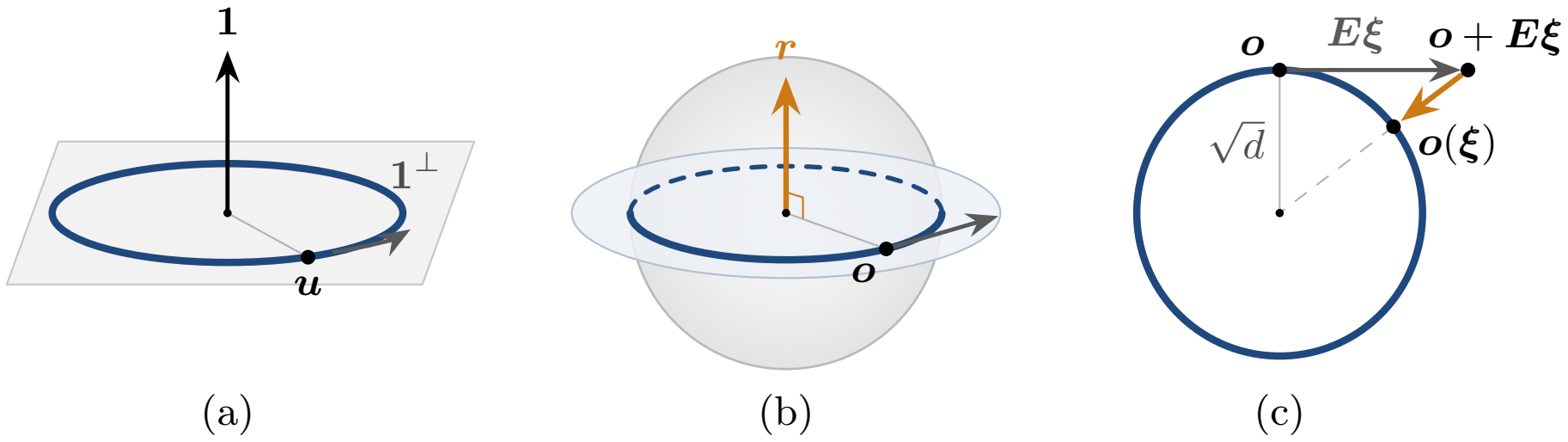
The attacker cannot take these derivatives in every direction, for two reasons.
First, every input satisfies \(\bm\Pi\bm u=\bm u\) and \(\|\bm u\|^2=d\).
The inputs therefore lie on a sphere in \(\bm 1^\perp\), and an input can only move along this sphere (Fig.~\ref{fig:mlp-window}a).
Second, the attacker observes \(\bm R_\perp(\bm u)=\bm D_{\bm u}\bm R(\bm u)\) of~\eqref{eq:observable-residual}, not \(\bm R(\bm u)\) itself.
Along a direction \(\bm r\perp\bm 1\) it reads
\[
  \bm r^\top\bm R_\perp(\bm u)=\bm r^\top\bm R(\bm u)-\tfrac1d\,(\bm r^\top\bm u)\,\bigl(\bm u^\top\bm R(\bm u)\bigr).
\]
The second term is unknown to the attacker and changes as \(\bm u\) moves, but it vanishes when \(\bm r\perp\bm u\).
A derivative is computed from the outputs at several nearby inputs, so \(\bm r\) must be perpendicular to all of them.
No such \(\bm r\) exists if the input moves in every direction of the sphere.
We therefore let the input move only inside a fixed subspace and read the output along a direction perpendicular to this subspace (Fig.~\ref{fig:mlp-window}b).

To build the subspace, we split \(\bm 1^\perp\) into two halves.
Let the columns of \(\bm E\in\mathbb R^{d\times n}\) be orthonormal vectors in \(\bm 1^\perp\) with \(n=\lceil(d-1)/2\rceil\), so \(n=384\) for GPT-2.
The input moves along the columns of \(\bm E\).
Let the columns of \(\bm E_c\) be an orthonormal basis of the rest of \(\bm 1^\perp\).
This half holds the starting input and the directions along which we read.
The input starts at a base point \(\bm o\) in the span of \(\bm E_c\) with \(\|\bm o\|^2=d\).
We take \(\bm o\) perpendicular to all moving directions because a step along \(\bm o\) itself would only change the length of the input, which the scaling below removes.
A step \(\bm\xi\in\mathbb R^n\) gives \(\bm o+\bm E\bm\xi\).
This point leaves the sphere, because \(\bm E^\top\bm o=\bm 0\) gives \(\|\bm o+\bm E\bm\xi\|^2=d+\|\bm\xi\|^2\).
Scaling it back to length \(\sqrt d\) gives the input (Fig.~\ref{fig:mlp-window}c)
\begin{equation}
  \bm o(\bm\xi)=\sqrt d\,\frac{\bm o+\bm E\bm\xi}{\|\bm o+\bm E\bm\xi\|}.
  \label{eq:mlp-chart}
\end{equation}
Each \(\bm\xi\in\mathbb R^n\) thus gives one input near \(\bm o=\bm o(\bm 0)\), and we differentiate in \(\bm\xi\).

Every input \(\bm o(\bm\xi)\) lies in the span of \(\bm o\) and the columns of \(\bm E\).
We read the output along a unit vector \(\bm r\) in the span of \(\bm E_c\) with \(\bm r\perp\bm o\).
This \(\bm r\) is perpendicular to \(\bm 1\), to \(\bm o\) and to every column of \(\bm E\), hence to every input \(\bm o(\bm\xi)\), and
\begin{equation}
  \bm r^\top\bm R_\perp\bigl(\bm o(\bm\xi)\bigr)=\bm r^\top\bm R\bigl(\bm o(\bm\xi)\bigr)\qquad\text{for all }\bm\xi .
  \label{eq:mlp-blind}
\end{equation}
For a fixed base point \(\bm o\) and output direction \(\bm r\), the attacker thus observes the true value \(\bm r^\top\bm R(\bm o(\bm\xi))\) as a function of \(\bm\xi\).
Its Hessian at \(\bm\xi=\bm 0\) is an \(n\times n\) matrix, which the attacker computes by finite differences from queries at small \(\bm\xi\).

\begin{lemma}[Hessian]
  \label{lem:mlp-hess}
  For each block \(\ell\), let \(\bm z^{(\ell)}=\overline{\bm W}_{\rm fc}^{(\ell)}\bm o+\overline{\bm b}_{\rm fc}^{(\ell)}\).
  The Hessian of \(\bm\xi\mapsto\bm r^\top\bm R_\perp(\bm o(\bm\xi))\) at \(\bm\xi=\bm 0\) is
  \begin{equation}
    \begin{aligned}
      \bm H(\bm o,\bm r)
      &=\sum_{\ell=1}^{L}\bigl(\overline{\bm W}_{\rm fc}^{(\ell)}\bm E\bigr)^\top\bm\Lambda^{(\ell)}\,\overline{\bm W}_{\rm fc}^{(\ell)}\bm E-\kappa\,\bm I_n\\
      &=\sum_{\ell=1}^{L}\sum_{j=1}^{d_{\rm ffn}}\bm\Lambda^{(\ell)}_{j,j}\,\bigl(\overline{\bm W}_{\rm fc}^{(\ell)}\bm E\bigr)_{j,:}^\top\bigl(\overline{\bm W}_{\rm fc}^{(\ell)}\bm E\bigr)_{j,:}-\kappa\,\bm I_n,
    \end{aligned}
    \label{eq:mlp-hess}
  \end{equation}
  where \(\bm\Lambda^{(\ell)}=\mathrm{diag}\bigl((\overline{\bm W}_{\rm pr}^{(\ell)\top}\bm r)\odot\phi''(\bm z^{(\ell)})\bigr)\) and
  \[
    \kappa=\frac1d\sum_{\ell,h}\bm r^\top\bm U_h^{(\ell)}\bm o
    +\frac1d\sum_{\ell}\bigl(\overline{\bm W}_{\rm pr}^{(\ell)\top}\bm r\bigr)^\top\bigl(\phi'(\bm z^{(\ell)})\odot\overline{\bm W}_{\rm fc}^{(\ell)}\bm o\bigr).
  \]
\end{lemma}
\begin{proof}
  By~\eqref{eq:mlp-blind}, it suffices to differentiate \(\bm r^\top\bm R(\bm o(\bm\xi))\) with \(\bm R\) from~\eqref{eq:mlp-R}.
  Since \(\|\bm o+\bm E\bm\xi\|^2=d+\|\bm\xi\|^2\), expanding~\eqref{eq:mlp-chart} gives
  \(\bm o(\bm\xi)=\bm o+\bm E\bm\xi-\frac{\|\bm\xi\|^2}{2d}\,\bm o+O(\|\bm\xi\|^3)\).
  The constants do not depend on \(\bm\xi\), so their Hessian is \(\bm 0\).
  For one head, \(\bm r^\top\bm U_h^{(\ell)}\bm o(\bm\xi)\) is a constant, plus a term linear in \(\bm\xi\), plus \(-\frac{\|\bm\xi\|^2}{2d}\bm r^\top\bm U_h^{(\ell)}\bm o\), up to \(O(\|\bm\xi\|^3)\).
  Only the last term has a nonzero Hessian, namely \(-\frac1d(\bm r^\top\bm U_h^{(\ell)}\bm o)\,\bm I_n\), since \(\|\bm\xi\|^2\) has Hessian \(2\bm I_n\).
  For neuron \(j\) of block \(\ell\), let \(\bm v^\top\) be row \(j\) of \(\overline{\bm W}_{\rm fc}^{(\ell)}\bm E\).
  Its input moves from \(z_j^{(\ell)}\) to \(z_j^{(\ell)}+\delta\) with
  \(\delta=\bm v^\top\bm\xi-\frac{\|\bm\xi\|^2}{2d}(\overline{\bm W}_{\rm fc}^{(\ell)}\bm o)_j+O(\|\bm\xi\|^3)\).
  The part of \(\phi(z_j^{(\ell)}+\delta)\) that is quadratic in \(\bm\xi\) is
  \(\tfrac12\phi''(z_j^{(\ell)})(\bm v^\top\bm\xi)^2-\frac{\|\bm\xi\|^2}{2d}\phi'(z_j^{(\ell)})(\overline{\bm W}_{\rm fc}^{(\ell)}\bm o)_j\),
  with Hessian \(\phi''(z_j^{(\ell)})\,\bm v\bm v^\top-\frac1d\phi'(z_j^{(\ell)})(\overline{\bm W}_{\rm fc}^{(\ell)}\bm o)_j\,\bm I_n\).
  Multiplying by the output weight \((\overline{\bm W}_{\rm pr}^{(\ell)\top}\bm r)_j\) and summing over all heads and neurons gives~\eqref{eq:mlp-hess}.
\end{proof}

Each neuron thus contributes one rank-one matrix, built from its input weight along the moving directions, the row \((\overline{\bm W}_{\rm fc}^{(\ell)}\bm E)_{j,:}\).
We call \(\bm\Lambda^{(\ell)}_{j,j}\) the coefficient of the neuron.
It is the output weight of the neuron along \(\bm r\) times \(\phi''\) at its input.
The heads contribute only to the multiple \(\kappa\) of \(\bm I_n\).

\subsubsection{Input weights.}
\paragraph{The subspace of Hessians.}
One Hessian does not reveal the neurons, because many different sums of rank-one matrices give the same matrix.
The attacker can, however, change the base point \(\bm o\) and the output direction \(\bm r\).
The rank-one matrix of a neuron depends only on its input weight and on \(\bm E\), so it does not change.
Only its coefficient and the number \(\kappa\) change.
All Hessians therefore lie in the subspace
\begin{equation}
  \mathcal H=\mathrm{span}\Bigl\{(\overline{\bm W}_{\rm fc}^{(\ell)}\bm E)_{j,:}^\top(\overline{\bm W}_{\rm fc}^{(\ell)}\bm E)_{j,:}
  \;:\;\ell\in[L],\ j\in[d_{\rm ffn}]\Bigr\}+\mathrm{span}\{\bm I_n\}
  \label{eq:mlp-S}
\end{equation}
of the symmetric \(n\times n\) matrices.

The problem is now to find the rank-one matrices in \(\mathcal H\).
This requires \(\mathcal H\) to be much smaller than the space of all symmetric \(n\times n\) matrices, whose dimension is \(n(n+1)/2\).
If \(\mathcal H\) were that whole space, every rank-one matrix would lie in it, and the neurons would not stand out.
For GPT-2, \(\mathcal H\) has dimension at most \(K+1=36{,}865\), where \(K=Ld_{\rm ffn}\), while \(n(n+1)/2=73{,}920\).
We assume that the parameters and the random choices of the attack are non-degenerate in the following sense.
\begin{itemize}
  \item[(N1)] The \(K+1\) matrices in~\eqref{eq:mlp-S} are linearly independent,
    and every rank-one matrix in \(\mathcal H\) is a multiple of one of the \(K\) neuron matrices.
  \item[(N2)] The Hessians at the chosen base points and output directions span \(\mathcal H\).
  \item[(N3)] The linear systems~\eqref{eq:mlp-mixed}, \eqref{eq:mlp-out} and~\eqref{eq:mlp-orient} have unique solutions, up to the multiple of \(\bm\Pi\) stated with~\eqref{eq:mlp-out}.
\end{itemize}
Condition (N1) is the uniqueness condition of the subspace power method of Kileel and Pereira~\cite{kileel2019subspace}, and it can hold only if \(K+1<n(n+1)/2\).
Fornasier et al.\ identify networks with one hidden layer by finding the rank-one matrices in a subspace spanned by Hessians~\cite{fornasier2021robust}.
Condition (N2) asks for enough base points.
Each base point allows \(n_c-1\) independent output directions, where \(n_c=d-1-n=383\) is the number of columns of \(\bm E_c\), so we take \(P\) base points with \(P(n_c-1)>K+1\).

\paragraph{Rank-one search.}
By (N2), the span of the observed Hessians is \(\mathcal H\).
The attacker then searches for every unit vector \(\bm x\in\mathbb R^n\) such that \(\bm x\bm x^\top\) lies in \(\mathcal H\).
For a neuron, write \(\bm v^\top\) for its row of \(\overline{\bm W}_{\rm fc}^{(\ell)}\bm E\).
Every neuron gives a solution, because \(\bm v\bm v^\top\) lies in \(\mathcal H\), so \(\bm x=\bm v/\|\bm v\|\) is found.
By (N1) there are no other solutions, because a rank-one matrix in \(\mathcal H\) is a multiple of some \(\bm v\bm v^\top\).
The search therefore gives the input weight of every neuron along the moving directions, up to its length and its sign.
It does not give the block of the neuron, so the attacker holds an unlabeled set of \(K\) unit vectors.
We label the recovered neurons by \(k\in[K]\) in an arbitrary order and write \(\bm w_k^\top\), \(b_k\) and \(\bm a_k\) for the row of \(\overline{\bm W}_{\rm fc}^{(\ell)}\), the entry of \(\overline{\bm b}_{\rm fc}^{(\ell)}\) and the column of \(\overline{\bm W}_{\rm pr}^{(\ell)}\) of neuron \(k\).
In the formulas we still write a neuron as \((\ell,j)\), its block and its position in the block, and Section~\ref{sec:order} recovers \(\ell\).

Once the rank-one matrices are known, each observed Hessian is a linear combination of them and \(\bm I_n\).
By (N1), a linear solve gives this combination.
The coefficient of \(\bm x\bm x^\top\) in it is \(\|\bm v\|^2\bm\Lambda^{(\ell)}_{j,j}\), the coefficient of the neuron times \(\|\bm v\|^2\).

\paragraph{Components along \texorpdfstring{\(\bm E_c\)}{Ec}.}
The search gives the input weight of a neuron only along the columns of \(\bm E\), and its components along \(\bm E_c\) are still missing.
To obtain them, the attacker replaces one of the two derivatives by a derivative along a direction in the span of \(\bm E_c\).
Let \(\bm t\) be a unit vector in the span of \(\bm E_c\) with \(\bm t\perp\bm o\), and let the input move along \(\bm t\) as well:
\(\bm o(\bm\xi,\tau)=\sqrt d\,(\bm o+\bm E\bm\xi+\tau\bm t)/\|\bm o+\bm E\bm\xi+\tau\bm t\|\).
The output is read along a direction \(\bm r\) in the span of \(\bm E_c\) with \(\bm r\perp\bm o\) and \(\bm r\perp\bm t\), so that~\eqref{eq:mlp-blind} holds again.
The computation in the proof of Lemma~\ref{lem:mlp-hess} gives, at \(\bm\xi=\bm 0\) and \(\tau=0\),
\begin{equation}
  \frac{\partial^2}{\partial\bm\xi\,\partial\tau}\,\bm r^\top\bm R_\perp\bigl(\bm o(\bm\xi,\tau)\bigr)
  =\sum_{\ell=1}^{L}\sum_{j=1}^{d_{\rm ffn}}\bm\Lambda^{(\ell)}_{j,j}\,\bigl(\overline{\bm W}_{\rm fc}^{(\ell)}\bm E\bigr)_{j,:}^\top\,\bigl(\overline{\bm W}_{\rm fc}^{(\ell)}\bm t\bigr)_j .
  \label{eq:mlp-mixed}
\end{equation}
The heads and the constants drop out, because \(\bm o(\bm\xi,\tau)\) has no term in \(\bm\xi\tau\).
Compared with the second line of~\eqref{eq:mlp-hess}, the derivative in \(\tau\) replaces one factor \((\overline{\bm W}_{\rm fc}^{(\ell)}\bm E)_{j,:}\) by the number \((\overline{\bm W}_{\rm fc}^{(\ell)}\bm t)_j\), the input weight of the neuron along \(\bm t\).

We choose each pair \((\bm o,\bm r)\) in~\eqref{eq:mlp-mixed} among the pairs whose Hessian was measured.
For neuron \(k\), the window Hessian gives the coefficient of its unit projector. Write \(\hat{\bm x}_k=\varepsilon_k\bm E^\top\bm w_k/\|\bm E^\top\bm w_k\|\), where \(\varepsilon_k\in\{\pm1\}\) records the chosen orientation.
In these coordinates the unknown for direction \(\bm t\) is \(\chi_{k,\bm t}=\varepsilon_k\bm w_k^\top\bm t/\|\bm E^\top\bm w_k\|\). Equation~\eqref{eq:mlp-mixed} is linear in the \(K\) such components.
Each output direction \(\bm r\) gives \(n\) equations, and there are \(n_c-2\) independent choices of \(\bm r\).
For GPT-2 this gives \(146{,}304\) equations for \(36{,}864\) unknowns.
Solving the system for directions \(\bm t\) that together span \(\bm E_c\) gives the complementary components in this same normalization.
Together with the part along \(\bm E\), this gives the whole row \((\overline{\bm W}_{\rm fc}^{(\ell)})_{j,:}\), up to the same length and sign.

\subsubsection{Scale and bias.}
\begin{figure}[!htb]
  \centering
  \begin{tikzpicture}[>=Stealth,line cap=round,line join=round,x=1.25cm,y=1.6cm,
    declare function={gu(\z)=max(-6,min(6,0.79788456*(\z+0.044715*\z*\z*\z)));
      ga(\z)=0.79788456*(1+0.134145*\z*\z);
      gpp(\z)=(1-tanh(gu(\z))*tanh(gu(\z)))*(ga(\z)+\z/2*(0.214064*\z-2*tanh(gu(\z))*ga(\z)*ga(\z)));}]
    \definecolor{deepblue}{RGB}{31,73,125}
    \definecolor{ochre}{RGB}{204,121,22}
    \def\cf{1.6}
    \draw[->,gray!70] (-3.1,0) -- (2.4,0) node[right,black,font=\small] {\(\zeta\)};
    \draw[->,gray!70] (-3.0,-0.45) -- (-3.0,1.45) node[above,black,font=\small] {coefficient};
    \draw[deepblue,line width=1.6pt,domain=-2.9:2.2,samples=150,smooth]
      plot (\x,{\cf*gpp(2*\x+1)});
    \foreach \x in {-2.6,-2.2,-1.8,-1.5,-1.25,-1.0,-0.8,-0.6,-0.45,-0.3,-0.15,0.0,0.15,0.3,0.5,0.7,1.0,1.4,1.8}
      \fill[ochre] (\x,{\cf*gpp(2*\x+1)}) circle (1.5pt);
    \def\zm{-1.2093}\def\zp{0.2093}
    \fill[black] (\zm,0) circle (2pt); \fill[black] (\zp,0) circle (2pt);
    \node[font=\small] at (\zm-0.2,-0.36) {\(\zeta_-\)};
    \node[font=\small] at (\zp+0.2,-0.36) {\(\zeta_+\)};
    \draw[<->,black!75,thick] (\zm,-0.55) -- node[below,font=\scriptsize] {distance \(=2z_\star/|s|\)} (\zp,-0.55);
    \draw[gray!60,thin] (\zm,-0.05) -- (\zm,-0.6); \draw[gray!60,thin] (\zp,-0.05) -- (\zp,-0.6);
    \draw[gray,dashed] (-0.5,-0.05) -- (-0.5,1.3);
    \node[above,font=\scriptsize] at (-0.5,1.3) {midpoint \(=-b/s\)};
    \node[font=\scriptsize,gray!60!black,above left=-1pt] at (\zm,0.02) {input \(=-z_\star\)};
    \node[font=\scriptsize,gray!60!black,above right=-1pt] at (\zp,0.02) {input \(=z_\star\)};
  \end{tikzpicture}
  \caption{
    Recovering the scale and the bias of one neuron, drawn for \(s=2\) and \(b=1\).
    Each dot is the coefficient of the neuron at one base point, plotted against the known number \(\zeta\).
    The dots trace the bell curve \(\phi''\).
    The input values at the crossings are \(\pm z_\star\), with \(z_\star\approx1.4185\). On the \(\zeta\)-axis the crossings are \(2z_\star/|s|\) apart and their midpoint is \(-b/s\).
  }
  \label{fig:mlp-bell}
\end{figure}
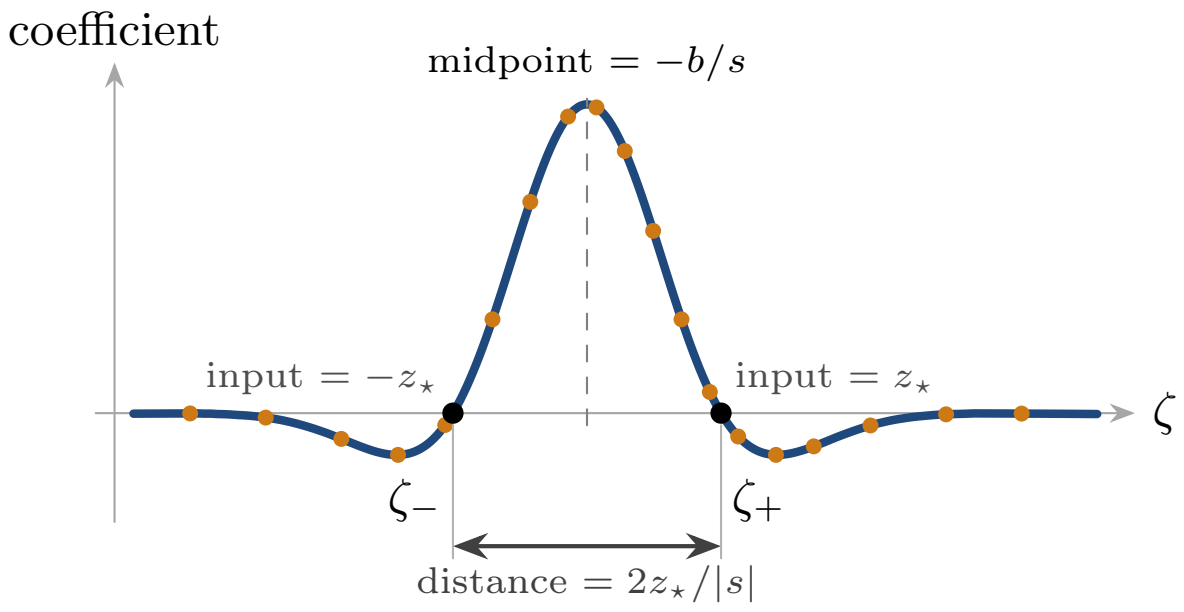
The input weight of neuron \(j\) of block \(\ell\) is now known up to one number.
We write \((\overline{\bm W}_{\rm fc}^{(\ell)})_{j,:}=s\,\bm\omega^\top\) with a known vector \(\bm\omega\) and an unknown scale \(s\neq0\), which includes the sign.
The bias \(b=(\overline{\bm b}_{\rm fc}^{(\ell)})_j\) is also unknown.
Both enter the coefficient that the search gives at every base point:
\begin{equation}
  \|\bm v\|^2\,\bm\Lambda^{(\ell)}_{j,j}
  =\|\bm v\|^2\,\bigl(\overline{\bm W}_{\rm pr}^{(\ell)\top}\bm r\bigr)_j\;\phi''(s\zeta+b),
  \qquad \zeta=\bm\omega^\top\bm o .
  \label{eq:mlp-bell}
\end{equation}
The attacker fixes \(\bm r\) and changes only the base point \(\bm o\), keeping it in the span of \(\bm E_c\) with \(\bm o\perp\bm r\).
The factor in front of \(\phi''\) then stays the same, and \(\zeta\) is known at every base point.
Plotted against \(\zeta\), the coefficients therefore trace the curve \(\phi''(s\zeta+b)\) up to a constant factor (Fig.~\ref{fig:mlp-bell}).

Let \(z_\star\approx1.4185\) denote the positive root of the second derivative of GPT-2's tanh-GELU. The other root is \(-z_\star\).
Suppose the prefactor in~\eqref{eq:mlp-bell} is nonzero and both roots lie in the range of \(s\bm\omega^\top\bm o+b\) as the admissible base point \(\bm o\) varies. The observed curve then has two crossings at \(\zeta_\pm\), where \(s\zeta_\pm+b=\pm z_\star\).
Their distance and their midpoint give
\begin{equation}
  |s|=\frac{2z_\star}{|\zeta_+-\zeta_-|},
  \qquad
  \frac bs=-\frac{\zeta_++\zeta_-}{2}.
  \label{eq:mlp-scale}
\end{equation}
Since \(\phi''\) is even, \((s,b)\) and \((-s,-b)\) give the same curve. Under the two-crossing condition,~\eqref{eq:mlp-scale} determines the pair up to this common sign.
In practice we fit the curvature profile \(c\,\phi''(s\zeta+b)\) to the measured coefficients by least squares using the available base points. This fit can also be evaluated when the sampled range misses a crossing.

We write \(\widehat{\bm W}_{\rm fc}^{(\ell)}\) and \(\widehat{\bm b}_{\rm fc}^{(\ell)}\) for the values recovered with an arbitrary choice of this sign.
Then \(\widehat{\bm W}_{\rm fc}^{(\ell)}=\bm\Sigma^{(\ell)}\overline{\bm W}_{\rm fc}^{(\ell)}\) and \(\widehat{\bm b}_{\rm fc}^{(\ell)}=\bm\Sigma^{(\ell)}\overline{\bm b}_{\rm fc}^{(\ell)}\) for an unknown diagonal matrix \(\bm\Sigma^{(\ell)}\) with entries \(\pm1\).

\subsubsection{Signs and output weights.}
The remaining unknowns are the output weights \(\overline{\bm W}_{\rm pr}^{(\ell)}\) and the signs.
As Canales-Mart\'{\i}nez et al.~\cite{canales2024polynomial} do for the last hidden layer of a ReLU network, we obtain the signs from a system of linear equations.
For this we split GELU into a linear part and an even part.
Since \(\phi(z)-\phi(-z)=z\),
\begin{equation}
  \phi(z)=\tfrac12 z+\psi(z),\qquad \psi(z)=\phi(z)-\tfrac12 z,
  \label{eq:mlp-even}
\end{equation}
where \(\psi(-z)=\psi(z)\).
Flipping the sign of a recovered neuron does not change \(\psi\) at its input, so every \(\psi(\widehat{\bm W}_{\rm fc}^{(\ell)}\bm u+\widehat{\bm b}_{\rm fc}^{(\ell)})\) is known.
Inserting~\eqref{eq:mlp-even} into~\eqref{eq:mlp-R} gives
\begin{equation}
  \bm R(\bm u)=\bm M\bm u+\sum_{\ell=1}^{L}\overline{\bm W}_{\rm pr}^{(\ell)}\,\psi\bigl(\widehat{\bm W}_{\rm fc}^{(\ell)}\bm u+\widehat{\bm b}_{\rm fc}^{(\ell)}\bigr)+\bm\mu,
  \label{eq:mlp-out}
\end{equation}
where the matrix \(\bm M\) collects all terms linear in \(\bm u\) and the vector \(\bm\mu\) collects all constants,
\[
\begin{aligned}
  \bm M&=\sum_{\ell,h}\bm U_h^{(\ell)}+\frac12\sum_{\ell}\overline{\bm W}_{\rm pr}^{(\ell)}\bm\Sigma^{(\ell)}\widehat{\bm W}_{\rm fc}^{(\ell)},\\
  \bm\mu&=\overline{\bm p}_1+\sum_{\ell}\bigl(\overline{\bm b}_O^{(\ell)}+\overline{\bm b}_{\rm pr}^{(\ell)}\bigr)
  +\frac12\sum_{\ell}\overline{\bm W}_{\rm pr}^{(\ell)}\bm\Sigma^{(\ell)}\widehat{\bm b}_{\rm fc}^{(\ell)}.
\end{aligned}
\]
The signs appear only in \(\bm M\) and \(\bm\mu\).

\paragraph{Output weights.}
In~\eqref{eq:mlp-out}, the unknowns \(\overline{\bm W}_{\rm pr}^{(\ell)}\), \(\bm M\) and \(\bm\mu\) all enter linearly, with \(\bm\mu\) as the constant term.
For a chosen input \(\bm u\), the matrix \(\bm D_{\bm u}\) and every value of \(\psi\) are known numbers, so each observed \(\bm R_\perp(\bm u)\) gives \(d\) coordinate equations in these unknowns. At most \(d-2\) are independent because the response lies in the tangent space.
The attacker makes more queries than there are unknowns and solves the equations by least squares.
This gives every \(\overline{\bm W}_{\rm pr}^{(\ell)}\) and \(\bm\mu\).
It gives \(\bm M\) only up to adding a multiple of \(\bm\Pi\), because \(\bm D_{\bm u}\bm u=\bm 0\).

\paragraph{Signs.}
The signs come from \(\bm M\).
Section~\ref{sec:attn} gives every head \(\bm U_h^{(\ell)}\), and subtracting them leaves
\begin{equation}
  \bm M-\sum_{\ell,h}\bm U_h^{(\ell)}=\frac12\sum_{\ell}\overline{\bm W}_{\rm pr}^{(\ell)}\bm\Sigma^{(\ell)}\widehat{\bm W}_{\rm fc}^{(\ell)}+c\,\bm\Pi
  \label{eq:mlp-orient}
\end{equation}
for some number \(c\), which appears because \(\bm M\) is known only up to a multiple of \(\bm\Pi\).
The unknowns of~\eqref{eq:mlp-orient} are the \(K\) signs, which are the diagonal entries of the \(\bm\Sigma^{(\ell)}\), and the number \(c\).
The right side is linear in them, so~\eqref{eq:mlp-orient} is a linear system of \(d^2\) equations in \(K+1\) unknowns, and by (N3) its solution is unique.
The signs give \(\overline{\bm W}_{\rm fc}^{(\ell)}=\bm\Sigma^{(\ell)}\widehat{\bm W}_{\rm fc}^{(\ell)}\) and \(\overline{\bm b}_{\rm fc}^{(\ell)}=\bm\Sigma^{(\ell)}\widehat{\bm b}_{\rm fc}^{(\ell)}\), and \(c\) is discarded.

\paragraph{Constants.}
Finally, the signs give the constant part of~\eqref{eq:mlp-R}.
By the definition of \(\bm\mu\),
\begin{equation}
  \bm c_{\rm ref}:=\overline{\bm p}_1+\sum_{\ell}\bigl(\overline{\bm b}_O^{(\ell)}+\overline{\bm b}_{\rm pr}^{(\ell)}\bigr)
  =\bm\mu-\frac12\sum_{\ell}\overline{\bm W}_{\rm pr}^{(\ell)}\bm\Sigma^{(\ell)}\widehat{\bm b}_{\rm fc}^{(\ell)},
  \label{eq:reference-position-bias-sum}
\end{equation}
and every term on the right is now known.
A single position gives only this sum, because the constants enter~\eqref{eq:mlp-R} only through it.
Section~\ref{sec:consts} separates them.

\subsection{Assigning Heads and Neurons to Blocks Using \(\bm F_2\)}
\label{sec:order}

Sections~\ref{sec:attn} and~\ref{sec:mlp} determine the canonical parameters of the \(G=LH\) attention heads and the \(K=Ld_{\rm ffn}\) MLP neurons, together with the reference constant sum \(\bm c_{\rm ref}\) in~\eqref{eq:reference-position-bias-sum}. Retain the head labels \(g\in[G]\) and neuron labels \(k\in[K]\) fixed in those sections. The remaining architectural unknowns are their block assignments \(\ell_{\rm H}:[G]\to[L]\) and \(\ell_{\rm M}:[K]\to[L]\). The first-order sum in~\eqref{eq:R} can be evaluated without either assignment. At second order, a component can respond to an update made earlier in the network, so its contribution depends on which components precede it.

\paragraph{Relative position offsets from \(\bm F_1\).}
We first determine the positional information needed to interpret these second-order responses. For an admissible direction \(\bm u\), let \(\bm U_t(\bm u)\) denote the sequence of \(t\) identical rows \(\bm u^\top\). In~\eqref{eq:R}, every head averages copies of the same leading normalized vector \(\bm u\), and every final-position MLP is evaluated at \(\bm u\). The aggregate block contribution is therefore independent of \(t\). Comparing the projected responses at lengths \(t\) and \(1\) gives
\begin{equation}
\bm R_\perp\bigl(\bm U_t(\bm u)\bigr)-\bm R_\perp\bigl(\bm U_1(\bm u)\bigr)
=\bm D_{\bm u}\Delta\bm p_t,
\qquad
\Delta\bm p_t:=\overline{\bm p}_t-\overline{\bm p}_1.
\label{eq:relative-position-contrast}
\end{equation}
Within \(\bm1^\perp\), the kernel of \(\bm D_{\bm u}\) is spanned by \(\bm u\). Since \(\Delta\bm p_t\in\bm1^\perp\), the responses~\eqref{eq:relative-position-contrast} at two noncollinear admissible directions therefore determine \(\Delta\bm p_t\) uniquely. For any sequence of length \(N\), the constant term in~\eqref{eq:R} is now known: it equals \(\bm c_{\rm ref}+\Delta\bm p_N\). The head and neuron terms in the same equation are also known, so the full first-order update \(\bm R(\bm U)\), including its component along \(\bm u_N\), can be evaluated before any component has been assigned to a block.

\paragraph{Block order in the second-order response.}
Write the final canonical residual state as \(\lambda\bm u_N+\bm R(\bm U)+\lambda^{-1}\bm S(\bm U)+O(\lambda^{-2})\). By the canonical readout~\eqref{eq:can-out}, the coefficient \(\bm F_2(\bm U)\) in~\eqref{eq:flat} is the image under \(\overline{\bm W}_U\) of the final LayerNorm coefficient at order \(\lambda^{-2}\). This coefficient belongs to \(\bm1^\perp\), on which the readout is injective by the assumption in Section~\ref{subsec:readout}. Let \(\bm C_f(\bm u,\bm r)\) denote the coefficient of \(\lambda^{-2}\) in \(\mathrm{LN}_0(\lambda\bm u+\bm r)\). This coefficient includes the term \(-\epsilon\bm u/2\) from the LayerNorm denominator (Appendix~\ref{app:flat}). That term cancels in contrasts with the same final direction. Since both arguments of \(\bm C_f\) are known, we obtain the projected second-order residual update
\begin{equation}
\bm T_2(\bm U)
:=\overline{\bm W}_U^{+}\bm F_2(\bm U)
  -\bm C_f\bigl(\bm u_N,\bm R(\bm U)\bigr)
=\bm D_{\bm u_N}\bm S(\bm U).
\label{eq:order-second-response}
\end{equation}
Proposition~\ref{prop:flat} explains how order enters \(\bm S\). All attention heads in a block read the same incoming residual state, so one head can affect another head's input only from a strictly earlier block. The MLP reads the state after the attention update, so a head can affect a neuron in its own block as well as in a later block. These two architectural facts give the strict and non-strict order relations used below.

\paragraph{Assigning attention heads to blocks.}
Consider two length-three sequences that differ by exchanging their first two input directions and have the same final direction. At the final position, each head has the same leading response to the two prefixes because its weighted sum is invariant under their simultaneous reordering. This holds head by head, so the leading attention updates entering each final-position MLP also agree. At the two prefix positions, the leading MLP updates follow the exchanged input directions. Each additive sublayer bias is shared across positions, so its contributions after normalization are exchanged as well. In the final-position attention sum, these contributions are permuted together with their corresponding prefix values and therefore cancel in the contrast. Two effects retain information about the prefix slots: the position vectors remain attached to their original slots, and the causal mask lets the second slot read the first. In the difference of~\eqref{eq:order-second-response}, the positional contribution is determined by \(\Delta\bm p_2\) and the recovered heads. The remaining order-dependent contributions are indexed by strict head precedence. Writing \(\bm h_{g'\to g}\) for the contrast contribution of head \(g\) responding to the leading update of head \(g'\), the relation for each such exchange is
\begin{equation}
\Delta\bm T_2-\bm b_{\rm pos}
=\sum_{g'\ne g}\theta_{g',g}\,\bm h_{g'\to g},
\qquad
\theta_{g',g}:=\mathbb I\!\left[\ell_{\rm H}(g')<\ell_{\rm H}(g)\right],
\label{eq:order-head-precedence}
\end{equation}
where \(\Delta\bm T_2\) and \(\bm b_{\rm pos}\) use the same ordering of the two sequences in the difference. The precedence indicators are identifiable if distinct admissible head assignments with different precedence relations give different contrasts. Linear independence of the ordered-pair contributions across the observations is a sufficient condition.

Once the precedence indicators are determined, each head's block number follows by counting its predecessors. If head \(g\) belongs to block \(\ell\), the heads that strictly precede it occupy exactly the first \(\ell-1\) blocks. Each of those blocks contains \(H\) heads. Hence
\begin{equation}
\ell_{\rm H}(g)
=1+\frac{1}{H}\sum_{g'\ne g}\theta_{g',g}.
\label{eq:order-head-block}
\end{equation}
Heads in the same block have the same predecessor count, and neither strictly precedes the other. Thus~\eqref{eq:order-head-block} determines the block assignment while preserving the within-block permutation freedom of the canonical model.

\paragraph{Assigning MLP neurons using heads of known depth.}
The assigned heads now provide depth references for the neurons, which we call the \emph{head ruler}. For neuron \(k\), define \(t_{k,\ell}:=\mathbb I[\ell\le\ell_{\rm M}(k)]\). The non-strict inequality includes the attention update in the neuron's own block. In particular, \(t_{k,1}=1\) for every neuron. Consider paired length-two sequences with the same final direction and different first directions. In their difference of~\eqref{eq:order-second-response}, terms depending only on the final direction cancel. The relative order of neuron \(k\) and the heads in block \(\ell\) enters through \(t_{k,\ell}\) and \(1-t_{k,\ell}\). The absolute reference position and the cumulative sublayer biases entering intermediate blocks remain unknown, although the full first-order update in~\eqref{eq:order-second-response} is known for each sequence. Collect these remaining positional and bias quantities in \(\bm\eta\). After collecting known terms, the stacked second-order contrasts have the form
\begin{equation}
\bm z=\bm A\bm t+\bm B\bm\eta,
\qquad
\bm t=(t_{k,\ell})_{k\in[K],\,2\le\ell\le L},
\label{eq:order-neuron-assignment}
\end{equation}
where \(\bm A\) collects the head--neuron interaction coefficients and \(\bm B\) collects the coefficients of the auxiliary quantities. The block indicators are uniquely determined provided that \(\bm A(\bm t-\bm t')\notin\operatorname{col}(\bm B)\) for any two distinct admissible indicator arrays \(\bm t,\bm t'\). Under this condition, varying the unknown constants cannot reproduce a change of neuron assignment. Since the entries equal to one correspond exactly to the blocks up to and including the neuron's own block, its label is \(\ell_{\rm M}(k)=1+\sum_{\ell=2}^{L}t_{k,\ell}\).

Under the stated distinguishability conditions, all \(G=144\) heads and \(K=36{,}864\) neurons of GPT-2 small have now been assigned to their respective blocks, up to permutations within each block. The remaining additive parameters are constrained by the reference sum~\eqref{eq:reference-position-bias-sum} and the relative offsets~\eqref{eq:relative-position-contrast}. Section~\ref{sec:consts} uses finite-scale observations to separate the position embeddings from the \(2L\) additive sublayer biases.

\subsection{Recovering Position Embeddings and Sublayer Biases at Finite Scales}
\label{sec:consts}

Sections~\ref{subsec:readout}--\ref{sec:order} determine the effective readout, the canonical head and neuron parameters, and their block assignments under the conditions stated there. In particular, the scalar bias \(b_k\) inside each GELU activation is already known. The remaining parameters are the canonical position vectors \(\overline{\bm p}_t\) and the two biases added to the residual stream in each block: the attention output bias \(\overline{\bm b}_O^{(\ell)}\) and the MLP output bias \(\overline{\bm b}_{\rm pr}^{(\ell)}\). For GPT-2 small, the \(L=12\) blocks contribute \(2L=24\) such bias vectors. The relative position offsets are known, while the reference position vector remains coupled to the sum of these biases.

\paragraph{Constraints inherited from the first-order response.}
Equation~\eqref{eq:reference-position-bias-sum} determines the sum of the reference position vector and all sublayer biases, and~\eqref{eq:relative-position-contrast} determines \(\Delta\bm p_t=\overline{\bm p}_t-\overline{\bm p}_1\). Combining the two identities gives the following constraint for every \(t\in[N_{\max}]\), including \(t=1\), for which \(\Delta\bm p_1=\bm 0\):
\begin{equation}
\overline{\bm p}_t
=\bm c_{\rm ref}+\Delta\bm p_t
-\sum_{\ell=1}^{L}\bigl(\overline{\bm b}_O^{(\ell)}+\overline{\bm b}_{\rm pr}^{(\ell)}\bigr).
\label{eq:position-bias-constraint}
\end{equation}
Thus each candidate tuple of \(2L\) sublayer biases fixes the entire canonical position table. The only free variables needed below are the bias vectors, all of which belong to \(\bm 1^\perp\) by~\eqref{eq:can-value} and~\eqref{eq:can-neuron}.

\paragraph{Finite-scale logit observations.}
The two biases in a block illustrate how finite-scale observations can distinguish tuples with the same sum. Adding \(\bm h\in\bm 1^\perp\) to \(\overline{\bm b}_O^{(\ell)}\) and subtracting it from \(\overline{\bm b}_{\rm pr}^{(\ell)}\) preserves the position table in~\eqref{eq:position-bias-constraint}. Within block \(\ell\), however, the first change shifts the residual state passed to the MLP, while the compensating change enters only after the MLP has been evaluated. The MLP response can therefore change, and this difference can propagate to the final logits. We use the exact last-position logits \(F(\lambda\bm U)\) at finite scales \(\lambda>0\) to distinguish the remaining parameters.

Let \(\bm B\in(\bm 1^\perp)^{2L}\) collect the candidate attention and MLP output biases in block order. Write \(\bm\theta(\bm B)\) for the canonical parameters obtained by inserting these biases and their associated position table from~\eqref{eq:position-bias-constraint} into the model of Definition~\ref{def:canonical}, with all other parameters fixed at the values determined above. For a finite collection \(\mathcal Q_{\rm fin}\) of scale--input pairs, we compare the candidate and observed logits directly through the nonlinear least-squares objective
\begin{equation}
\mathcal L(\bm B)
:=\frac12\sum_{(\lambda,\bm U)\in\mathcal Q_{\rm fin}}
\left\|F_{\bm\theta(\bm B)}(\lambda\bm U)-F(\lambda\bm U)\right\|_2^2,
\qquad
\bm B\in(\bm 1^\perp)^{2L}.
\label{eq:finite-scale-logit-loss}
\end{equation}

\paragraph{Local identifiability of the remaining constants.}
Let \(\bm r(\bm B)\) denote the vector obtained by stacking the logit residuals in~\eqref{eq:finite-scale-logit-loss}, and let \(\bm J(\bm B)\) be its Jacobian in orthonormal coordinates on \((\bm 1^\perp)^{2L}\). This derivative includes the dependence of every position vector on \(\bm B\) through~\eqref{eq:position-bias-constraint}. The residual map \(\bm r\) is smooth because GELU and softmax are smooth and LayerNorm uses \(\epsilon>0\). At the true bias tuple \(\bm B^\star\), the candidate model reproduces the exact observations, so \(\bm r(\bm B^\star)=\bm 0\). The Hessian of \(\mathcal L\) at \(\bm B^\star\) therefore equals the Gauss--Newton matrix \(\bm J(\bm B^\star)^\top\bm J(\bm B^\star)\). If \(\bm J(\bm B^\star)\) has full column rank \(2L(d-1)\), this matrix is positive definite. It follows that \(\bm B^\star\) is a strict local minimizer and the unique zero-residual bias tuple in a neighborhood of the truth.

Under this local rank condition, substituting the identified bias tuple into~\eqref{eq:position-bias-constraint} determines every \(\overline{\bm p}_t\) and gives local uniqueness of the joint position and bias parameters. This completes the idealized analysis of the parameter groups in Definition~\ref{def:canonical}, with heads and neurons specified up to permutation within their assigned blocks. The next section considers their estimation from finite-precision observations.

\section{Instantiating the Extraction Attack in Practice}
\label{sec:practical}

The ideal analysis recovers parameters from the coefficients of \(F(\lambda\bm U)\) as \(\lambda\to\infty\) and from derivatives of those coefficients with respect to the input directions. In practice, each query returns FP64 logits at a finite scale. Increasing \(\lambda\) suppresses higher-order terms but also makes the first- and second-order signals smaller relative to the leading logits. Differentiation amplifies the remaining observation error, which then propagates across stages, because each stage holds the parameters of the earlier stages fixed. A further difficulty arises within the MLP itself. A neuron can contribute weak curvature throughout the sampled region or appreciable curvature at only a few sampled points. These two cases require different measurements.

We address these difficulties in the order in which they arise in the attack. We begin by estimating the coefficients and their derivatives from logits at finite scales (Section~\ref{subsec:practical-coefficients}). The attention stage of Section~\ref{sec:attn} relies on such derivatives, and any error it leaves in the head parameters affects the fitted neuron signs and every later fit that holds the heads fixed. We therefore refine the attention parameters against the undifferentiated contrasts of Section~\ref{sec:attn} before the neurons are fitted (Section~\ref{subsec:practical-attention}). Finally, we turn to the MLP and treat the two cases of uneven curvature separately. We separate the window directions of neurons whose curvature is weak throughout the sampled region, and we supplement the measurements of Section~\ref{sec:mlp} for neurons whose curvature is appreciable at only a few base points (Section~\ref{subsec:practical-neurons}). Last, we refine the neurons jointly and fit the constants (Section~\ref{sec:refine}). We retain the notation of the ideal analysis throughout.

\subsection{Extrapolating Asymptotic Coefficients and Derivatives}
\label{subsec:practical-coefficients}

\paragraph{Finite-scale coefficient estimates.} Fix an input \(\bm U\). At a single large scale, the term \(\lambda^{-2}\bm F_2(\bm U)\) can approach the rounding error in the leading logits, whereas at smaller scales the higher-order terms can be appreciable. We therefore evaluate \(F(\lambda_m\bm U)\) at distinct scales \(0<\lambda_1<\cdots<\lambda_M\). For \(2\le P<M\), we replace the limits in~\eqref{eq:ideal-coefficient-limits} by a linear combination that reproduces the coefficient of interest and cancels the other powers through degree \(P\).
\begin{equation}
\widehat{\bm F}_j(\bm U)
  :=\sum_{m=1}^{M}w_{j,m}F(\lambda_m\bm U),
\qquad
\sum_{m=1}^{M}w_{j,m}\lambda_m^{-p}
  =\delta_{jp}
\quad
\begin{gathered}
0\le p\le P,\\[-2pt]
j\in\{0,1,2\}.
\end{gathered}
\label{eq:practical-coefficient-weights}
\end{equation}
For fixed scale ratios and a fixed extrapolation rule on those ratios, the weights for coefficient \(j\) grow as \(O(\lambda_1^j)\). The first uncancelled term therefore contributes \(O(\lambda_1^{j-P-1})\), while an error of at most \(\varepsilon_{\rm obs}\) in each observation can contribute as much as \(\varepsilon_{\rm obs}\sum_m|w_{j,m}|\). For the MLP measurements, we estimate the residual update by least squares on the tangent space at the final direction \(\bm u\). With observed first-order coefficient \(\bm g\), the estimate is \((\widehat{\overline{\bm W}}_U\bm D_{\bm u})^+\bm g\). Small singular values of the readout restricted to this tangent space amplify observation error. We use the estimated covariance of this decoded error to whiten the window observations across output directions.

\paragraph{Contrasts with a common final direction.} The two sequences in~\eqref{eq:attn-prefix-contrast} have the same final direction and hence the same \(\bm F_0\). For the attention contrasts in~\eqref{eq:attn-prefix-contrast}, we first form \(F(\lambda_m\bm U)-F(\lambda_m\bm U')\) at each scale and then apply the extrapolation weights to these differences. The expansion of the contrast starts at \(p=1\), so its moment conditions in~\eqref{eq:practical-coefficient-weights} can start there. For the prefix exchange in Section~\ref{sec:order}, the first-order responses also agree, and the conditions can start at \(p=2\). In exact arithmetic, taking a difference commutes with applying any fixed set of weights. In FP64, taking the difference first keeps the common leading term out of the weighted accumulation. The accuracy of the difference still depends on the precision of the two logits returned at each scale.

\paragraph{Derivatives on the sphere.} To estimate the Hessian in~\eqref{eq:mlp-hess}, let \(g(\tau)=\bm r^\top\bm R_\perp(\bm o(\tau\bm v))\) be the exact scalar response along a direction \(\bm v\in\mathbb R^n\) of the chart~\eqref{eq:mlp-chart}, and let \(\widehat g(\tau)\) denote its finite-scale estimate. For chart step \(h\), we use a centered stencil whose coefficients satisfy \(\sum_{i=1}^{S}c_i i^2=1\), and \(\sum_{i=1}^{S}c_i i^{2m}=0\) for \(2\le m\le S\). If the sampled values have error at most \(\varepsilon_{\rm obs}\), the estimate satisfies
\begin{equation}
\widehat{g''}(0)
 :=\frac{1}{h^2}\sum_{i=1}^{S}c_i
   \bigl(\widehat g(ih)+\widehat g(-ih)-2\widehat g(0)\bigr)
 =g''(0)+O(h^{2S})
       +O\!\left(\frac{\varepsilon_{\rm obs}}{h^2}\right).
\label{eq:practical-centered-curvature}
\end{equation}
The same directional estimates give mixed entries by polarization, including those of~\eqref{eq:mlp-mixed}. Cancelling the lower even powers of \(h\) allows a larger step at a given truncation error, reducing the amplification of observation error by \(h^{-2}\).

\subsection{Refining Attention Parameters from Undifferentiated Responses}
\label{subsec:practical-attention}

\paragraph{Error propagation through attention subtraction.} Section~\ref{sec:attn} uses directional derivatives to separate the heads at a reference displacement. Errors in this separation enter the recovered value--output maps. At a single position, the heads contribute only the linear term \(\sum_g\bm U_g\bm u\) to~\eqref{eq:mlp-R}, which the Hessians of Section~\ref{sec:mlp} reduce to a multiple of the identity. In the ideal window Hessian, an error in \(\sum_g\widehat{\bm U}_g\) changes only the coefficient of the identity and leaves the unsigned window directions unchanged. The same error enters the single-position responses used to fit the neuron signs. Equation~\eqref{eq:attn-prefix-contrast} provides a way to refine the head parameters before this subtraction. It predicts a measurable response from the head parameters alone, with the MLP, position, and bias contributions already cancelled. We initialize the fit with the parameters from Section~\ref{sec:attn} and refine them against these undifferentiated responses. Here ``undifferentiated'' means that the contrast requires no derivative with respect to the input direction. Its first-order coefficient is still estimated from finite-scale logits.

\paragraph{Weighting the score equations.} At a fixed final direction \(\bar{\bm q}_r\), the score regression in Section~\ref{sec:attn} estimates \(\bm f_{g,r}=\bm W_g^\top\bar{\bm q}_r+\bm c_g\) from gates measured along chords \(\bm\delta_{r,j}\). A perturbation in a gate \(p\) produces a first-order perturbation in its logit larger by a factor \(1/[p(1-p)]\). Thus even a small absolute error in a nearly saturated gate can dominate an unweighted score fit. For the final regression, let \(\mathcal S_g\subset\bm 1^\perp\) be the 64-dimensional score subspace estimated for head \(g\) in the preliminary fit. At each final direction we fit 192 chord observations within \(\mathcal S_g\). With gate estimates \(\hat p_{g,r,j}\) clipped away from zero and one, the weighted score criterion is
\begin{equation}
\widehat{\bm f}_{g,r}
 \in\underset{\bm f\in\mathcal S_g}{\arg\min}\;
 \sum_j
 \bigl[\hat p_{g,r,j}(1-\hat p_{g,r,j})\bigr]^2
 \bigl(\bm f^\top\bm\delta_{r,j}
       -\sigma^{-1}(\hat p_{g,r,j})\bigr)^2 .
\label{eq:practical-weighted-score}
\end{equation}
To first order, this weighting puts the residuals back on the probability scale. The fitted vectors \(\widehat{\bm f}_{g,r}\) then enter the affine fit for \((\widehat{\bm W}_g,\widehat{\bm c}_g)\) from Section~\ref{sec:attn}.

\paragraph{Refining the value--output maps and gates.} We refine the head parameters by least squares against the measured repetition contrasts in~\eqref{eq:attn-prefix-contrast}. To preserve the rank bound in~\eqref{eq:can-value}, we write \(\widehat{\bm U}_g=\bm R_g\bm L_g^\top\), with \(d_{\rm head}\) columns in each factor. For a given sample, the \(1{:}1\) gate \(p\) of a head determines its gate at ratio \(a{:}b\) as \(ap/[ap+b(1-p)]\). We therefore fit one gate per head and sample across all measured ratios. With the gates fixed, we update the left factors by linear least squares while holding the right factors fixed, then reverse their roles. With both factors fixed, we update the gates against the same contrasts. After these updates, we fix the refined value--output factors and estimate gates anew from the score-regression contrasts. These gate estimates enter~\eqref{eq:practical-weighted-score}. We also use the refined maps to subtract the attention contribution from the single-position responses used in the MLP fit.
\subsection{Recovering Neurons with Uneven Curvature Signals}
\label{subsec:practical-neurons}

\paragraph{Weak and sparsely observed curvature.} The coefficient of a neuron's rank-one term in~\eqref{eq:mlp-hess} varies with the base point and the output direction. This produces two distinct difficulties. A neuron whose contribution is weak across the sampled Hessians can be missed when the search repeatedly returns stronger directions. A neuron whose curvature is appreciable at only a few base points can yield a recognizable window direction but too few independent observations to determine its components outside the window, its input norm, or its bias. The first difficulty concerns finding the unit vector \(\bm x\) of the rank-one search in Section~\ref{sec:mlp}. The second persists after that direction has been found.

\paragraph{Separating weak window directions.} Let \(\mathcal T:\operatorname{Sym}(n)\to\mathbb R^{n(n+1)/2}\) denote the isometric half-vectorization that scales off-diagonal entries by \(\sqrt{2}\), and let the orthonormal columns of \(\widehat{\bm U}_{\rm win}\) span the estimated \((K+1)\)-dimensional signal subspace in these coordinates after whitening the observations across output directions. The additional dimension accommodates the term \(\kappa\bm I_n\) in~\eqref{eq:mlp-hess}. For a candidate unit direction \(\bm x\), the squared residual below measures how much of its trace-one projector lies outside the estimated subspace.
\begin{equation}
\rho(\bm x)^2:=
\left\|
 \bigl(\bm I-\widehat{\bm U}_{\rm win}
                 \widehat{\bm U}_{\rm win}^{\top}\bigr)
 \mathcal T(\bm x\bm x^\top)
\right\|_2^2 .
\label{eq:practical-window-projector}
\end{equation}
We use this residual to assess candidate directions. The search itself optimizes a normalized projection quotient after removing the span of the accepted projectors and \(\mathcal T(\bm I_n)\). This permits nonorthogonal neuron directions. The largest singular value of the remaining curvature observations serves as a diagnostic for unexplained signal. When automatic sampling is enabled, a count below the known width \(K\) triggers additional base points, up to the sampling limit.

\paragraph{Supplementing neurons with sparse curvature.} A poorly constrained neuron can affect other neurons in the joint fit of their signs. Before fitting the signs, we supplement the measurements of directions whose curvature was appreciable at too few base points. Let \(\mathcal D\) denote the neurons whose mixed-curvature contributions are already well constrained, and let \(\mathcal S_p\subseteq[K]\setminus\mathcal D\) contain the remaining neurons with appreciable curvature at base point \(p\). Write \(\widehat\beta_{p,\bm r,k}\) for the fitted coefficient of the window projector and \(\chi_{k,\bm t}=\varepsilon_k\bm w_k^\top\bm t/\|\bm E^\top\bm w_k\|_2\) for the component along \(\bm t\), where the sign \(\varepsilon_k\in\{\pm1\}\) is the orientation chosen for \(\hat{\bm x}_k\). Subtracting the fitted contributions of \(\mathcal D\) from~\eqref{eq:mlp-mixed} gives the subwindow observation
\begin{equation}
\widehat H^{\rm mix}_{p,\bm r,i,\bm t}
-\sum_{k\in\mathcal D}
 \widehat\beta_{p,\bm r,k}(\hat{\bm x}_k)_i
 \widehat\chi_{k,\bm t}
=
\sum_{k\in\mathcal S_p}
 \widehat\beta_{p,\bm r,k}(\hat{\bm x}_k)_i
 \chi_{k,\bm t}
+e_{p,\bm r,i,\bm t},
\qquad i\in I\subseteq[n].
\label{eq:practical-subwindow-mixed}
\end{equation}
The error term includes measurement error, error in the fitted contributions, and weak curvature outside \(\mathcal D\cup\mathcal S_p\). When \(\mathcal S_p\) is small, a restricted coordinate set \(I\) suffices if the resulting system has full column rank for the missing components. We use these subwindow measurements to supplement the complementary directions and measurements at additional base points to constrain the \(\phi''\) profiles.

\subsection{Refining the Neurons and Fitting the Constants}
\label{sec:refine}

The curvature profiles give estimates of the output vectors \(\bm a_k\) and of the input weights and biases up to sign. With the output vectors fixed, we fit the sign choices and a common intercept to single-position responses after subtracting the projected contribution of the refined heads from \(\bm R_\perp(\bm u)\) at new admissible inputs. This uses the GELU identity in~\eqref{eq:mlp-even}. Gauss--Newton refinement then adjusts \(\bm w_k\), \(b_k\), and \(\bm a_k\) for all \(K\) neurons together with the common intercept. Both fits use function values.

We first fit the position vectors and individual sublayer biases under the first-order sum constraint in~\eqref{eq:position-bias-constraint}. This leaves \(24(d-1)=18{,}408\) free bias coordinates. We fit the finite-scale logits first at large scales and then jointly across scales. For the final fit over all \(1{,}024\) positions, we initialize from this solution and hold the measured relative position offsets fixed. The reference position and the 24 sublayer biases then vary together, giving \(25(d-1)=19{,}175\) free coordinates. The local rank condition of Section~\ref{sec:consts} applies to the initial constrained fit.

\section{Experiments on GPT-2 Small}
\label{sec:exp}

We ran the attack on GPT-2 small, observing only the logits at the last position.
With \(750{,}623{,}012\) queries it recovered all parameters of the model: the output layer for all \(50{,}257\) tokens, all 144 heads and all \(36{,}864\) neurons, each in its correct block, all \(1{,}024\) position vectors and all biases.
This section reports the setup (Section~\ref{subsec:exp-setup}), the evaluation of the extracted model (Section~\ref{subsec:exp-eval}), and the cost of the extraction (Section~\ref{subsec:exp-cost}).

\subsection{Setup}
\label{subsec:exp-setup}
The attacked model is GPT-2 small~\cite{radford2019language} with its public weights, computed in float64.
As in the attack model of Section~\ref{subsec:threat}, the attacker sends input vectors of length at most \(1{,}024\) and receives the \(50{,}257\) logits at the last position.
The true weights are used only to score the result after the attack.

We score each recovered parameter by its largest relative error, after matching the heads and neurons within each block.
We score the extracted model on real text: 200 sequences of \(1{,}024\) tokens from the test set of WikiText-103~\cite{merity2017pointer}, given to both models as token vectors.
Since attention is causal, the logits at position \(t\) of a sequence are the next-token logits for its first \(t\) tokens, so the 200 sequences give \(200\times1{,}024=204{,}800\) test inputs.

\subsection{Evaluation}
\label{subsec:exp-eval}
\paragraph{Parameters.}
We compare the recovered parameters with the public weights of GPT-2 small.
All 144 heads and all \(36{,}864\) neurons are in their correct blocks, 12 heads and \(3{,}072\) neurons in each block.
Table~\ref{tab:exp-params} lists the errors of the parameters.
Under the normalizations in Table~\ref{tab:exp-params}, the heads have errors of at most \(5.5\times10^{-7}\), the neurons at most \(8.7\times10^{-5}\), and the output layer at most \(6.2\times10^{-13}\).
The position vectors and the sublayer biases have errors up to \(2.8\times10^{-4}\), while the sum of the first position vector and all sublayer biases, which enters the logits, has error \(2.5\times10^{-6}\).

\begin{table}[t]
\caption{Largest relative errors of the recovered parameters of GPT-2 small.
The heads and neurons are first matched within each block.
For each head, neuron, row of \(\overline{\bm W}_U\), position vector and bias vector, the relative error is \(\|\hat{\bm x}-\bm x\|/\|\bm x\|\), where the norm is Euclidean for vectors and Frobenius for matrices and \(\hat{\bm x}\) is the recovered value; for the scalar bias \(b_k\) of neuron \(k\), it is \(|\hat b_k-b_k|/\|\bm w_k\|_2\).
The table lists the largest error over all items of each row.}
\label{tab:exp-params}
\centering
\renewcommand{\arraystretch}{1.4}
\setlength{\tabcolsep}{10pt}
\begin{tabular}{@{}clcc@{}}
\toprule
Component & Parameter & Number & Largest relative error\\
\midrule
\multirow{3}{*}{Heads} & \(\bm W_h^{(\ell)}\) & 144 & \(4.8\times10^{-7}\)\\
& \(\bm c_h^{(\ell)}\) & 144 & \(6.9\times10^{-8}\)\\
& \(\bm U_h^{(\ell)}\) & 144 & \(5.5\times10^{-7}\)\\
\midrule
\multirow{3}{*}{Neurons} & rows of \(\overline{\bm W}_{\rm fc}^{(\ell)}\) & \(36{,}864\) & \(4.2\times10^{-5}\)\\
& entries of \(\overline{\bm b}_{\rm fc}^{(\ell)}\) & \(36{,}864\) & \(2.5\times10^{-5}\)\\
& columns of \(\overline{\bm W}_{\rm pr}^{(\ell)}\) & \(36{,}864\) & \(8.7\times10^{-5}\)\\
\midrule
\multirow{2}{*}{Output layer} & rows of \(\overline{\bm W}_U\) & \(50{,}257\) & \(4.5\times10^{-13}\)\\
& \(\overline{\bm b}_U\) & 1 & \(6.2\times10^{-13}\)\\
\midrule
\multirow{3}{*}{Constants} & \(\overline{\bm p}_t\) & \(1{,}024\) & \(2.8\times10^{-4}\)\\
& \(\overline{\bm b}_O^{(\ell)}\) & 12 & \(1.9\times10^{-4}\)\\
& \(\overline{\bm b}_{\rm pr}^{(\ell)}\) & 12 & \(2.1\times10^{-4}\)\\
\bottomrule
\end{tabular}
\end{table}

\paragraph{Real text.}
At all \(204{,}800\) positions of the text, the extracted model predicts the same next token as GPT-2 small.
The perplexities of the two models on the text, \(29.019883\) for GPT-2 small and \(29.019876\) for the extracted model, differ by a relative \(2.2\times10^{-7}\).
The Kullback--Leibler divergence between their next-token distributions has mean \(3.1\times10^{-11}\) and maximum \(5.4\times10^{-9}\).
The relative error of the logits has median \(7.1\times10^{-7}\), 99th percentile \(5.7\times10^{-5}\), and maximum \(9.5\times10^{-3}\) over the \(204{,}800\) positions.

\begin{figure}[t]
  \centering
  \includegraphics[width=\linewidth]{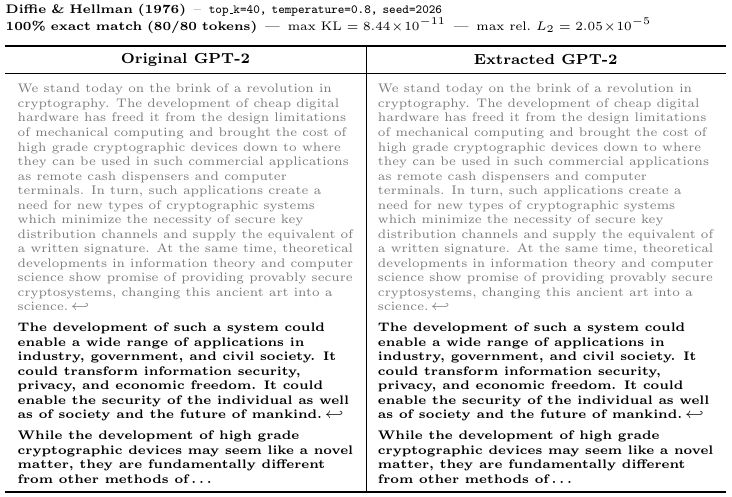}
\caption{The shared prompt appears in grey, followed by each model's
generated continuation in bold black. GPT-2 small and the extracted
model generated exactly the same sequence of 80 tokens.}
  \label{fig:gen}
\end{figure}

\paragraph{Generated text.}
Our extraction starts after the token embedding lookup, so for text
generation we use GPT-2 small's original token embedding table to map
the prompt and each model's own sampled tokens to input vectors.
The extracted model then computes logits using its recovered position
vectors, Transformer blocks, and output readout.
We prompted both models with the opening paragraph of the introduction
to Diffie and Hellman's \emph{New Directions in Cryptography} and used
top-$k$ sampling with $k=40$ and temperature $0.8$.
In the example shown in Fig.~\ref{fig:gen}, the two continuations match
token for token across all $80$ steps. The maximum KL divergence from
the original model's next-token distribution to the extracted model's,
computed over the full vocabulary before temperature scaling and top-$k$
truncation, was $8.44\times10^{-11}$.

\begin{figure}[t]
\centering
\includegraphics[width=\linewidth]{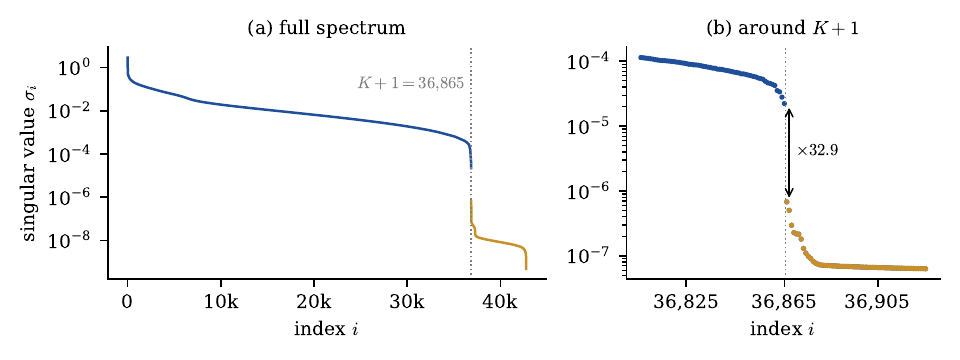}
\caption{Singular values of the observation matrix formed by stacking the half-vectorized window Hessians. (a)~The whole spectrum. (b)~The values around index \(K+1=36{,}865\), after which they drop by a factor of \(32.9\).}
\label{fig:exp-spectrum}
\end{figure}

\paragraph{Checks without the true weights.}
A real attacker has no true weights to compare with, and the attack provides two checks that need none.
First, we stack the half-vectorized window Hessians of Section~\ref{sec:mlp} as rows of an observation matrix. Its singular values should drop right after index \(K+1\), where \(K=36{,}864\) is the number of neurons known from the architecture; in the run they drop (Fig.~\ref{fig:exp-spectrum}) by a factor of \(32.9\) right after index \(36{,}865\), and the rank-one search accepts exactly \(36{,}864\) directions.
Second, we test the recovered head parameters and block assignments on 48 held-out three-token sequences. When the first two tokens are exchanged, the predicted second-order logit contrasts agree with those estimated from model queries to a relative error of \(1.90\times10^{-6}\) over the full vocabulary.

\subsection{Queries and Running Time}
\label{subsec:exp-cost}
On one NVIDIA A100 GPU, the attack extracted all parameters of GPT-2 small with \(7.5\times10^{8}\) queries in about 15 hours.
The neurons dominate the cost, with \(98.3\%\) of the queries (\(7.4\times10^{8}\)) and \(72\%\) of the time (about 11 hours).

\section{Conclusion}
\label{sec:concl}

We asked whether all parameters of a multi-block Transformer, with LayerNorm and residual connections, can be extracted from its logits alone.
For GPT-2 small they can: from the logits at the last position, our attack recovers all of its parameters, and the extracted model predicts the same next token as GPT-2 small at every position of real text.

LayerNorm has a scale-independent leading term for inputs with a nonzero centered component.
When the input vectors are scaled up, every block receives almost the same input as the first block, so the deep model behaves like a single wide layer, and the block order can first affect the second-order logit coefficient.
This uses nothing but the pre-LN residual structure, so every Transformer with this structure flattens in the same way.
Our GPT-2 small experiment demonstrates recovery of the canonical parameters through an interface that accepts arbitrary continuous input vectors and returns float64 logits at the last position.

We leave three questions open.
First, the neurons take almost all queries for GPT-2 small, so their cost must fall before the attack reaches larger models.
Second, an interface may return less than all logits, such as only the log-probabilities of the most likely tokens, or only the most likely token.
Third, in lower precisions such as float32 or bfloat16, the terms of the expansion in the scale are harder to read from the logits.

\bibliographystyle{splncs04}
\bibliography{reference}

\appendix
\section{Proof of Proposition~\ref{prop:flat}}
\label{app:flat}

Throughout, ``bounded'' means bounded as \(\lambda\to\infty\), and \(\bm D_{\bm u}=\bm\Pi-\frac1d\bm u\bm u^\top\) as in Section~\ref{subsec:readout}.
The proof rests on one property of LayerNorm.

\begin{lemma}[LayerNorm at large scale]
\label{lem:ln-large}
Let \(\bm\Pi\bm u=\bm u\), \(\bm u^\top\bm u=d\), and let \(\bm r\in\mathbb R^d\) be bounded.
Then
\begin{equation}
\mathrm{LN}_0(\lambda\bm u+\bm r)=\bm u+\frac1\lambda\,\bm D_{\bm u}\bm r+O(\lambda^{-2}).
\label{eq:ln-large}
\end{equation}
\end{lemma}
\begin{proof}
By Definition~\ref{def:ln}, \(\mathrm{LN}_0(\lambda\bm u+\bm r)=\bm\Pi\bm x/\sqrt{\|\bm\Pi\bm x\|^2/d+\epsilon/\lambda^2}\) with \(\bm x=\bm u+\bm r/\lambda\).
The term \(\epsilon/\lambda^2\) changes the result only by \(O(\lambda^{-2})\).
The map \(\bm x\mapsto\bm\Pi\bm x/\sqrt{\|\bm\Pi\bm x\|^2/d}\) sends \(\bm u\) to \(\bm u\), and its Jacobian at \(\bm u\) is \(\bm\Pi-\frac1d\bm u\bm u^\top=\bm D_{\bm u}\).
A first-order expansion with the step \(\bm r/\lambda\) gives~\eqref{eq:ln-large}.
\end{proof}

\begin{proof}[Proof of Proposition~\ref{prop:flat}]
We compute \(F_{\bm\theta}(\bm X)\), which equals \(F(\bm X)\), for \(\bm x_t=\lambda\bm u_t\).
For block \(\ell\) and position \(t\), let
\begin{equation}
\bm A_t^{(\ell)}=\sum_{h=1}^{H}\bm U_h^{(\ell)}\sum_{i\le t}\alpha^{(\ell)}_{h,t,i}\,\bm u_i+\overline{\bm b}_O^{(\ell)},
\qquad
\bm M_t^{(\ell)}=\overline{\bm W}_{\rm pr}^{(\ell)}\phi\bigl(\overline{\bm W}_{\rm fc}^{(\ell)}\bm u_t+\overline{\bm b}_{\rm fc}^{(\ell)}\bigr)+\overline{\bm b}_{\rm pr}^{(\ell)}
\label{eq:app-AM}
\end{equation}
be the outputs of the attention and the MLP of block \(\ell\) when every LayerNorm output is \(\bm u_t\), where \(\alpha^{(\ell)}_{h,t,i}=\mathrm{softmax}_{i\le t}\bigl(\bm u_t^\top\bm W_h^{(\ell)}\bm u_i+\bm c_h^{(\ell)\top}\bm u_i\bigr)\).
We show by induction on \(\ell\) that
\begin{equation}
\bm x_t^{(\ell)}=\lambda\bm u_t+\bm r_t^{(\ell)}+O(1/\lambda),\qquad
\bm r_t^{(\ell)}=\overline{\bm p}_t+\sum_{\ell'\le\ell}\bigl(\bm A_t^{(\ell')}+\bm M_t^{(\ell')}\bigr).
\label{eq:app-induct}
\end{equation}
The vector \(\bm r_t^{(\ell)}\) is the position vector plus the outputs of blocks \(1,\ldots,\ell\); it does not depend on \(\lambda\), so it is bounded.
\begin{enumerate}
\item \emph{Start.}
The input of block~1 is \(\bm x_t^{(0)}=\lambda\bm u_t+\overline{\bm p}_t\), which is~\eqref{eq:app-induct} for \(\ell=0\).
\item \emph{Attention of block \(\ell\).}
Assume~\eqref{eq:app-induct} for \(\ell-1\).
By Lemma~\ref{lem:ln-large}, \(\mathrm{LN}_0(\bm x_i^{(\ell-1)})=\bm u_i+O(1/\lambda)\).
The attention output in~\eqref{eq:can-y}, with the weights~\eqref{eq:can-alpha}, is a smooth function of these inputs, so it equals its value \(\bm A_t^{(\ell)}\) at the inputs \(\bm u_i\) up to \(O(1/\lambda)\).
Hence \(\bm y_t^{(\ell)}=\lambda\bm u_t+\bm r_t^{(\ell-1)}+\bm A_t^{(\ell)}+O(1/\lambda)\).
\item \emph{MLP of block \(\ell\).}
By Lemma~\ref{lem:ln-large} again, \(\mathrm{LN}_0(\bm y_t^{(\ell)})=\bm u_t+O(1/\lambda)\), so the MLP output in~\eqref{eq:can-x} is \(\bm M_t^{(\ell)}+O(1/\lambda)\).
Adding it to \(\bm y_t^{(\ell)}\) gives~\eqref{eq:app-induct} for \(\ell\).
\item \emph{Output.}
By~\eqref{eq:app-induct}, the final residual state is
\(\lambda\bm u_N+\bm R+O(\lambda^{-1})\), with \(\bm R\) as in~\eqref{eq:R}.
Applying Lemma~\ref{lem:ln-large} to this state in~\eqref{eq:can-out}
gives (i) and (ii).
\end{enumerate}

For (iii) we carry the same induction one order further.
By Lemma~\ref{lem:ln-large}, the inputs of the attention of block \(\ell\) are \(\bm u_i+\frac1\lambda\bm D_{\bm u_i}\bm r_i^{(\ell-1)}+O(\lambda^{-2})\).
Thus each head's first-order response depends on the position vectors and earlier block outputs through \(\bm r_i^{(\ell-1)}\) in~\eqref{eq:app-induct}.
In the same way, the input of a neuron of block \(\ell\) is \(\bm u_t+\frac1\lambda\bm D_{\bm u_t}\bigl(\bm r_t^{(\ell-1)}+\bm A_t^{(\ell)}\bigr)+O(\lambda^{-2})\), so the term it adds depends on the outputs of blocks \(1,\ldots,\ell-1\) and of the heads of block \(\ell\).
Summing these terms, \(\bm x_N^{(L)}=\lambda\bm u_N+\bm R+\frac1\lambda\bm S+O(\lambda^{-2})\), where \(\bm S\) is the sum of the terms added by all heads and neurons.
Let \(\mathcal N(\bm x)=\sqrt d\,\bm\Pi\bm x/\|\bm\Pi\bm x\|\) denote normalization with \(\epsilon=0\).
After factoring out \(\lambda\), the squared denominator of the final LayerNorm contains the additional term \(\epsilon/\lambda^2\).
Since \(\|\bm u_N\|^2/d=1\), its contribution at order \(\lambda^{-2}\) is \(-\epsilon\bm u_N/2\).
Taylor expansion of \(\mathcal N\) therefore gives
\[
\begin{aligned}
\bm C_f(\bm u_N,\bm R)
  &=\tfrac12 D^2\mathcal N(\bm u_N)[\bm R,\bm R]-\tfrac{\epsilon}{2}\bm u_N,\\
\bm F_2
  &=\overline{\bm W}_U\bigl(\bm D_{\bm u_N}\bm S+\bm C_f(\bm u_N,\bm R)\bigr).
\end{aligned}
\]
Thus the order of the blocks enters \(\bm F_2\) only through \(\bm S\), which gives (iii).
\end{proof}

\end{document}